\documentclass[sigconf,10pt,nonacm]{acmart}  %
\usepackage{pgfplots}
\usepgfplotslibrary{groupplots}
\pgfplotsset{compat=1.17}
\newcommand{\mlA}{0.8004}
\newcommand{\mlB}{1.9973}
\newcommand{\mlC}{5.9112}
\usetikzlibrary{positioning,arrows.meta,fit,shapes.misc,shapes.geometric,calc}
\usepackage{booktabs}
\usepackage{float} %
\usepackage{array}\newcolumntype{L}[1]{>{\raggedright\arraybackslash}p{#1}}
\usepackage{enumitem}
\usepackage{xcolor}
\usepackage{pifont}
\definecolor{npublue}{HTML}{1F5FAE}
\definecolor{fixorange}{HTML}{D9771C}
\definecolor{ctrlgray}{HTML}{8C8C8C}
\definecolor{racered}{HTML}{C0392B}
\definecolor{toolgreen}{HTML}{2E8B57}
\definecolor{softred}{HTML}{F2C4BE}
\definecolor{softgreen}{HTML}{CDE8D6}
\pgfplotsset{
  nd/.style={axis lines*=left, axis line style={black!55}, tick style={black!55}, major tick length=2pt,
    tick label style={font=\scriptsize, color=black!80}, label style={font=\footnotesize},
    title style={font=\footnotesize\bfseries, yshift=-1mm}, ymajorgrids, grid style={black!10, line width=0.3pt},
    legend style={font=\scriptsize, draw=none, fill=white, fill opacity=0.9, text opacity=1}, legend cell align=left},
  ndval/.style={nodes near coords, every node near coord/.append style={font=\scriptsize, color=black!75}},
}
\tikzset{ndnote/.style={font=\scriptsize, align=left, inner sep=1pt}}

\newcommand{\finding}[2]{\par\smallskip\noindent\colorbox{npublue!7}{\parbox{\dimexpr\columnwidth-2\fboxsep\relax}{\small\textbf{Finding #1.} #2}}\par\smallskip}
\setcopyright{none}
\renewcommand\footnotetextcopyrightpermission[1]{}
\providecommand{\appx}[1]{Appendix~\ref{#1}}
\usepackage{needspace}

\begin{document}
\title{NDGuard: Detecting and Fixing LLM Inference Nondeterminism on Edge NPUs}

\author{Shubham Gupta\textsuperscript{*}, Gagan Adithya Reddy\textsuperscript{*}\\ Aarav Muni\textsuperscript{\textdagger}, Pranav Gangwal\textsuperscript{\textdagger}, Aryama V Murthy, Priyesh Shukla}
\affiliation{\institution{International Institute of Information Technology}\city{Hyderabad}\country{India}}
\renewcommand{\shortauthors}{Gupta, Reddy, Muni, Gangwal, Murthy and Shukla}

\begin{abstract}
On-device language-model agents assume that greedy decoding is deterministic, so the same prompt on the same device should always return the same answer. We show that this assumption fails silently on mobile NPUs. On Qualcomm's Hexagon NPU, across three chip generations and three inference runtimes, identical requests return different answers with no reported error, while the NPUs of four other vendors, the CPUs and the GPUs repeat exactly under the same tests. The variation is most common in ordinary agent use, where long prompts run back to back and the chip warms up, but rarely shows up in a short test on a cool chip. On a Snapdragon 8 Elite, ten identical GSM8K passes scored anywhere from 13\% to 63\%, so a single pass would misrank two configurations 10 points apart in 37\% of comparisons. The changed answers are not random, since the same few alternatives return across days and chips. Through controlled ablations we trace the variation in llama.cpp to a timing race at two hand-offs inside the NPU's matrix multiply. A one-line fix removes it on all three NPU generations and returns the model's own answer at 6--10\% extra latency on typical prompts (up to 20\% on long ones). For runtimes whose code cannot be changed, a risk model predicts from chip temperature when answers are likely to change, and NDGuard, a drop-in proxy, detects a change while it happens by sending one of the application's own prompts twice and then applies a remedy. With the fix, every one of a monitoring agent's 3,560 steps repeated exactly. We release the fixes, NDGuard and a 30-minute stress test for checking any device at \url{https://github.com/Shub-amG-upta/ndguard}.
\end{abstract}

\maketitle
\begingroup\renewcommand{\thefootnote}{}\footnotetext{\raggedright\textsuperscript{*}Joint first and \textsuperscript{\textdagger}joint second authors. \{shubham.g, yerradoddi.reddy, aarav.muni, pranav.gangwal, aryama.murthy\}@students.iiit.ac.in, priyesh.shukla@iiit.ac.in}\addtocounter{footnote}{-1}\endgroup  %

\begin{figure}[t]
\centering
\begin{tikzpicture}
\begin{axis}[nd, width=\columnwidth, height=4.4cm, ybar, bar width=10pt, bar shift=0pt, ymin=0, ymax=1.0, clip=false,
  ylabel={GSM8K accuracy}, xlabel={Identical pass (same model, same questions, same settings)},
  xtick={1,...,10}, ytick={0,0.2,0.4,0.6,0.8}, xmin=0.4, xmax=10.6]
\draw[toolgreen, line width=1.8pt] (axis cs:0.4,0.72) -- (axis cs:10.6,0.72);
\addplot[fill=racered!75, draw=none, ndval, nodes near coords style={/pgf/number format/fixed, /pgf/number format/precision=2, fill=white, inner sep=0.8pt}]
  coordinates {(1,0.57)(2,0.32)(3,0.33)(4,0.14)(5,0.13)(6,0.57)(7,0.63)(8,0.19)(9,0.38)(10,0.31)};
\node[ndnote, anchor=south west, text=toolgreen!80!black, font=\scriptsize\bfseries] at (axis cs:0.45,0.735) {With Fix B, 0.72 on every pass};
\node[ndnote, anchor=south east, text=racered, font=\scriptsize\bfseries] at (axis cs:10.55,0.735) {Default, 0.13 to 0.63};
\draw[black!35, dashed] (axis cs:5.5,0) -- (axis cs:5.5,0.69);
\draw[black!35, dashed] (axis cs:5.5,0.80) -- (axis cs:5.5,0.98);
\node[ndnote, text=black!55] at (axis cs:3,0.93) {Session 1};
\node[ndnote, text=black!55] at (axis cs:8,0.93) {Session 2};
\end{axis}
\end{tikzpicture}
\vspace{-2mm}
\caption{The same 100 GSM8K questions, asked ten times, were 13\,\% to 63\,\% correct at llama.cpp's default, mostly because replies collapsed into @ tokens, and 72\,\% correct every time with Fix B at 3 HVX threads. Snapdragon 8 Elite NPU, Llama 3.2 3B, 4-bit, greedy decoding.}
\label{fig:teaser}
\Description{Bar chart of ten identical GSM8K passes: default accuracy varies between 0.13 and 0.63, the fixed setting is 0.72 on every pass.}
\end{figure}
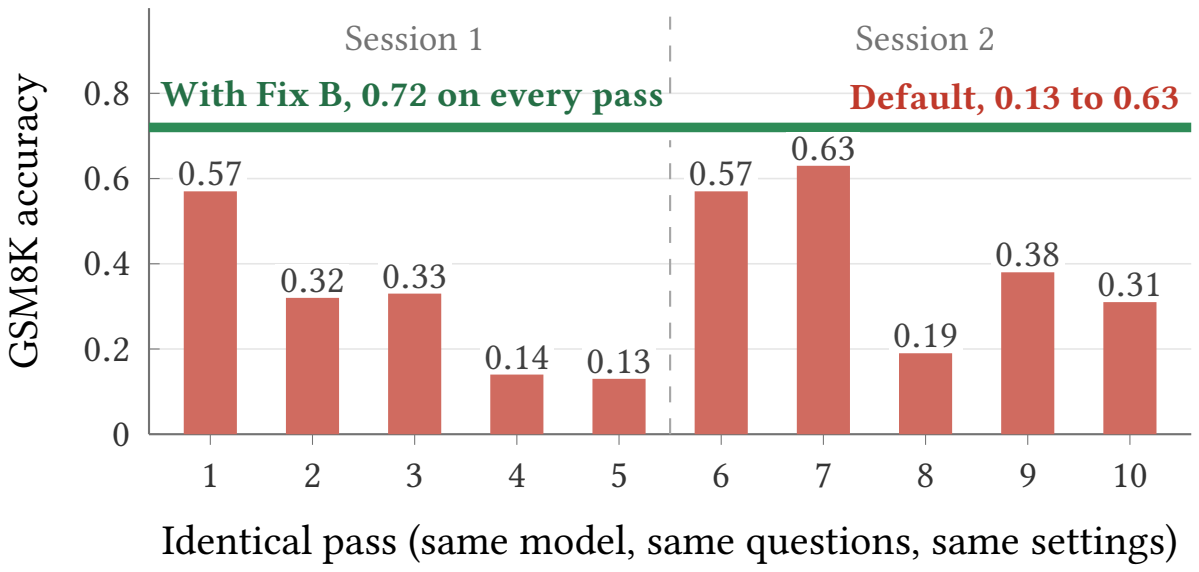

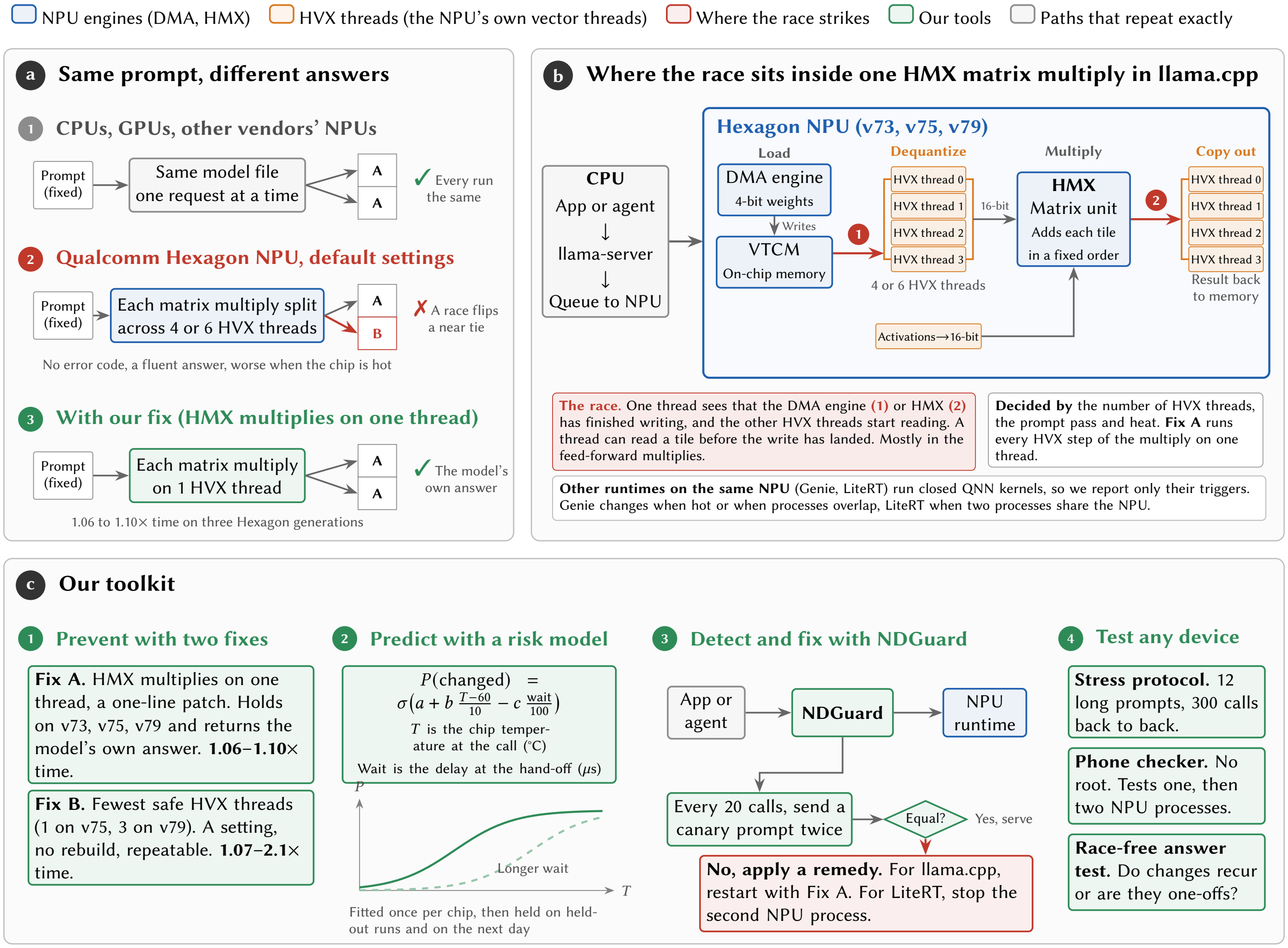
\begin{figure*}[t]
\centering
\resizebox{\textwidth}{!}{%
\begin{tikzpicture}[font=\sffamily\small, >=Stealth,
  panel/.style={draw=black!25, rounded corners=4pt, line width=0.6pt, fill=black!1.5},
  ptitle/.style={font=\sffamily\bfseries\large, anchor=north west},
  pnum/.style={circle, fill=black!80, text=white, font=\sffamily\bfseries\small, inner sep=1.6pt, minimum size=5mm},
  snum/.style={circle, fill=#1, text=white, font=\sffamily\bfseries\scriptsize, inner sep=1pt, minimum size=4.2mm},
  stitle/.style={font=\sffamily\bfseries, text=#1, anchor=west},
  box/.style={draw=#1, fill=#1!8, rounded corners=2pt, line width=0.8pt, align=center, inner sep=3pt},
  prompt/.style={draw=black!45, fill=white, rounded corners=1pt, minimum width=10mm, minimum height=8mm, align=center, font=\sffamily\scriptsize},
  ans/.style={draw=black!45, fill=white, minimum width=6.5mm, minimum height=5.5mm, font=\sffamily\scriptsize\bfseries},
  arr/.style={->, line width=0.8pt, black!60},
  racearr/.style={->, line width=1.0pt, racered},
  note/.style={font=\sffamily\scriptsize, text=black!70, align=center},
  thr/.style={draw=fixorange, fill=fixorange!12, rounded corners=1pt, minimum width=6mm, minimum height=4.2mm, font=\sffamily\tiny, inner sep=1pt}]

\node[anchor=west] (lg) at (0,0.55) {%
  \tikz{\node[box=npublue, minimum width=4mm, minimum height=3mm]{};} NPU engines (DMA, HMX)\quad
  \tikz{\node[box=fixorange, minimum width=4mm, minimum height=3mm]{};} HVX threads (the NPU's own vector threads)\quad
  \tikz{\node[box=racered, minimum width=4mm, minimum height=3mm]{};} Where the race strikes\quad
  \tikz{\node[box=toolgreen, minimum width=4mm, minimum height=3mm]{};} Our tools\quad
  \tikz{\node[box=ctrlgray, minimum width=4mm, minimum height=3mm]{};} Paths that repeat exactly};

\draw[panel] (0,0) rectangle (8.6,-8.3);
\node[pnum] at (0.45,-0.45) {a};
\node[ptitle] at (0.8,-0.15) {Same prompt, different answers};

\node[snum=ctrlgray] at (0.45,-1.35) {1};
\node[stitle=black!70] at (0.75,-1.35) {CPUs, GPUs, other vendors' NPUs};
\node[prompt] (p1) at (1.0,-2.3) {Prompt\\ (fixed)};
\node[box=ctrlgray, minimum width=27mm, minimum height=9mm] (m1) at (3.6,-2.3) {Same model file\\ one request at a time};
\node[ans] (a1x) at (6.3,-2.05) {A}; \node[ans] (a1y) at (6.3,-2.6) {A};
\draw[arr] (p1) -- (m1); \draw[arr] (m1.east) -- (a1x.west); \draw[arr] (m1.east) -- (a1y.west);
\node[note, anchor=west] at (6.8,-2.3) {\textcolor{toolgreen}{\large\ding{51}} Every run\\ the same};

\node[snum=racered] at (0.45,-3.55) {2};
\node[stitle=racered] at (0.75,-3.55) {Qualcomm Hexagon NPU, default settings};
\node[prompt] (p2) at (1.0,-4.5) {Prompt\\ (fixed)};
\node[box=npublue, minimum width=27mm, minimum height=9mm] (m2) at (3.6,-4.5) {Each matrix multiply split\\ across 4 or 6 HVX threads};
\node[ans] (a2x) at (6.3,-4.25) {A}; \node[ans, draw=racered, text=racered] (a2y) at (6.3,-4.8) {B};
\draw[arr] (p2) -- (m2); \draw[arr] (m2.east) -- (a2x.west); \draw[racearr] (m2.east) -- (a2y.west);
\node[note, anchor=west] at (6.8,-4.5) {\textcolor{racered}{\large\ding{55}} A race flips\\ a near tie};
\node[note] at (3.6,-5.35) {No error code, a fluent answer, worse when the chip is hot};

\node[snum=toolgreen] at (0.45,-6.25) {3};
\node[stitle=toolgreen] at (0.75,-6.25) {With our fix (HMX multiplies on one thread)};
\node[prompt] (p3) at (1.0,-7.2) {Prompt\\ (fixed)};
\node[box=toolgreen, minimum width=27mm, minimum height=9mm] (m3) at (3.6,-7.2) {Each matrix multiply\\ on 1 HVX thread};
\node[ans] (a3x) at (6.3,-6.95) {A}; \node[ans] (a3y) at (6.3,-7.5) {A};
\draw[arr] (p3) -- (m3); \draw[arr] (m3.east) -- (a3x.west); \draw[arr] (m3.east) -- (a3y.west);
\node[note, anchor=west] at (6.8,-7.2) {\textcolor{toolgreen}{\large\ding{51}} The model's\\ own answer};
\node[note] at (3.6,-8.0) {1.06 to 1.10$\times$ time on three Hexagon generations};

\draw[panel] (8.9,0) rectangle (21.6,-8.3);
\node[pnum] at (9.35,-0.45) {b};
\node[ptitle] at (9.7,-0.15) {Where the race sits inside one HMX matrix multiply in llama.cpp};

\node[box=ctrlgray, minimum width=20mm, minimum height=24mm, align=center] (cpu) at (10.15,-3.25) {\textbf{CPU}\\[2pt] App or agent\\[1pt]$\downarrow$\\ llama-server\\[1pt]$\downarrow$\\ Queue to NPU};
\draw[->, line width=1pt, black!60] (cpu.east) -- (11.8,-3.25);

\draw[draw=npublue, line width=1pt, rounded corners=3pt, fill=npublue!3] (11.8,-1.0) rectangle (21.35,-5.55);
\node[font=\sffamily\bfseries, text=npublue, anchor=north west] at (11.9,-1.05) {Hexagon NPU (v73, v75, v79)};
\node[note, font=\sffamily\scriptsize\bfseries, text=black!65] at (13.0,-1.75) {Load};
\node[note, font=\sffamily\scriptsize\bfseries, text=fixorange] at (15.6,-1.75) {Dequantize};
\node[note, font=\sffamily\scriptsize\bfseries, text=black!65] at (18.05,-1.75) {Multiply};
\node[note, font=\sffamily\scriptsize\bfseries, text=fixorange] at (20.62,-1.75) {Copy out};
\node[box=npublue, minimum width=19mm, minimum height=8mm] (dma) at (13.0,-2.38) {DMA engine\\ \scriptsize 4-bit weights};
\node[box=npublue, minimum width=19mm, minimum height=7mm] (vtcm) at (13.0,-3.6) {VTCM\\ \scriptsize On-chip memory};
\draw[arr] (dma) -- node[right, note, font=\sffamily\tiny]{Writes} (vtcm);
\foreach \i/\y in {0/-2.2,1/-2.65,2/-3.1,3/-3.55} { \node[thr] (dq\i) at (15.6,\y) {HVX thread \i}; }
\draw[line width=0.8pt, fixorange] (14.97,-2.2) -- (14.85,-2.2) -- (14.85,-3.55) -- (14.97,-3.55);
\draw[line width=0.8pt, fixorange] (16.23,-2.2) -- (16.35,-2.2) -- (16.35,-3.55) -- (16.23,-3.55);
\node[note] at (15.6,-3.98) {4 or 6 HVX threads};
\draw[racearr] (vtcm.east |- 0,-3.45) -- (14.85,-3.45);
\node[snum=racered, inner sep=0.5pt, minimum size=3.6mm] at ($(vtcm.east |- 0,-3.45)!0.5!(14.85,-3.45) + (0,0.32)$) {1};
\node[thr, minimum width=17mm] (act) at (15.6,-4.85) {Activations$\to$16-bit};
\node[box=npublue, minimum width=19mm, minimum height=13mm] (hmx) at (18.05,-2.875) {\textbf{HMX}\\ Matrix unit\\ \scriptsize Adds each tile\\ \scriptsize in a fixed order};
\draw[arr] (16.35,-2.875) -- (hmx.west);
\node[note, font=\sffamily\tiny, anchor=south] at ($(16.35,-2.875)!0.5!(hmx.west) + (0,0.04)$) {16-bit};
\draw[arr] (act.east) -| (hmx.south);
\foreach \i/\y in {0/-2.2,1/-2.65,2/-3.1,3/-3.55} { \node[thr] (oc\i) at (20.62,\y) {HVX thread \i}; }
\draw[line width=0.8pt, fixorange] (19.99,-2.2) -- (19.87,-2.2) -- (19.87,-3.55) -- (19.99,-3.55);
\draw[racearr] (hmx.east) -- (19.87,-2.875);
\node[snum=racered, inner sep=0.5pt, minimum size=3.6mm] at ($(hmx.east)!0.5!(19.87,-2.875) + (0,0.32)$) {2};
\node[note] at (20.62,-4.05) {Result back\\ to memory};

\node[draw=racered, fill=racered!10, rounded corners=2pt, align=left, font=\sffamily\scriptsize, text width=69mm, minimum height=12mm, anchor=north west] (race) at (9.25,-5.8) {\textbf{\textcolor{racered}{The race.}} One thread sees that the DMA engine \textcolor{racered}{\textbf{(1)}} or HMX \textcolor{racered}{\textbf{(2)}} has finished writing, and the other HVX threads start reading. A thread can read a tile before the write has landed. Mostly in the feed-forward multiplies.};
\node[draw=black!40, fill=white, rounded corners=2pt, align=left, font=\sffamily\scriptsize, text width=44mm, minimum height=12mm, anchor=north east] (dec) at (21.25,-5.8) {\textbf{Decided by} the number of HVX threads, the prompt pass and heat. \textbf{Fix A} runs every HVX step of the multiply on one thread.};

\node[draw=black!30, fill=white, rounded corners=2pt, align=left, font=\sffamily\scriptsize, text width=118mm, anchor=north west] at (9.25,-7.2) {\textbf{Other runtimes on the same NPU} (Genie, LiteRT) run closed QNN kernels, so we report only their triggers. Genie changes when hot or when processes overlap, LiteRT when two processes share the NPU.};

\draw[panel] (0,-8.6) rectangle (21.6,-15.1);
\node[pnum] at (0.45,-9.05) {c};
\node[ptitle] at (0.8,-8.75) {Our toolkit};

\node[snum=toolgreen] at (0.45,-9.95) {1};
\node[stitle=toolgreen] at (0.75,-9.95) {Prevent with two fixes};
\node[box=toolgreen, text width=46mm, align=left, anchor=north west] (fa) at (0.4,-10.4) {\textbf{Fix A.} HMX multiplies on one thread, a one-line patch. Holds on v73, v75, v79 and returns the model's own answer. \textbf{1.06--1.10$\times$} time.};
\node[box=toolgreen, text width=46mm, align=left, anchor=north west] (fb) at (0.4,-12.5) {\textbf{Fix B.} Fewest safe HVX threads (1 on v75, 3 on v79). A setting, no rebuild, repeatable. \textbf{1.07--2.1$\times$} time.};

\node[snum=toolgreen] at (5.75,-9.95) {2};
\node[stitle=toolgreen] at (6.05,-9.95) {Predict with a risk model};
\node[box=toolgreen, text width=44mm, align=center, anchor=north west] (rm) at (5.7,-10.4) {$P(\text{changed}) = \sigma\!\left(a + b\,\frac{T-60}{10} - c\,\frac{\text{wait}}{100}\right)$\\[3pt] \scriptsize $T$ is the chip temperature at the call (\textdegree C)\\ \scriptsize Wait is the delay at the hand-off ($\mu$s)};
\begin{scope}[shift={(6.0,-14.2)}]
  \draw[->, black!50] (0,0) -- (4.3,0) node[right, note]{$T$};
  \draw[->, black!50] (0,0) -- (0,1.55) node[above, note]{$P$};
  \draw[toolgreen, line width=1pt, domain=0:4.1, samples=40] plot (\x, {1.35/(1+exp(-2.0*(\x-1.6)))});
  \draw[toolgreen!50, line width=1pt, dashed, domain=0:4.1, samples=40] plot (\x, {1.35/(1+exp(-2.0*(\x-2.9)))});
  \node[note, anchor=west] at (2.2,0.35) {Longer wait};
  \node[note, anchor=north west, text width=44mm, align=left] at (-0.3,-0.15) {Fitted once per chip, then held on held-out runs and on the next day};
\end{scope}

\node[snum=toolgreen] at (11.15,-9.95) {3};
\node[stitle=toolgreen] at (11.45,-9.95) {Detect and fix with NDGuard};
\node[box=ctrlgray, minimum width=13mm, minimum height=8mm] (app) at (11.85,-11.2) {App or\\ agent};
\node[box=toolgreen, minimum width=17mm, minimum height=8mm] (ng) at (14.15,-11.2) {\textbf{NDGuard}};
\node[box=npublue, minimum width=14mm, minimum height=8mm] (srv) at (16.55,-11.2) {NPU\\ runtime};
\draw[arr] (app) -- (ng); \draw[arr] (ng) -- (srv);
\node[box=toolgreen, text width=29mm, align=center] (can) at (12.75,-13.0) {Every 20 calls, send a canary prompt twice};
\node[diamond, draw=toolgreen, fill=toolgreen!8, aspect=2.2, inner sep=1pt, font=\sffamily\scriptsize, line width=0.8pt] (eq) at (15.55,-13.0) {Equal?};
\draw[arr] (ng.south) -- ++(0,-0.6) -| (can.north);
\draw[arr] (can) -- (eq);
\node[note, anchor=west] at (eq.east) {Yes, serve};
\node[box=racered, text width=54mm, align=left, anchor=north] (rem) at (14.55,-13.6) {\textbf{No, apply a remedy.} For llama.cpp, restart with Fix A. For LiteRT, stop the second NPU process.};
\draw[racearr] (eq.south) -- (eq.south |- rem.north);

\node[snum=toolgreen] at (18.0,-9.95) {4};
\node[stitle=toolgreen] at (18.3,-9.95) {Test any device};
\node[box=toolgreen, text width=31mm, align=left, anchor=north west] (t1) at (17.95,-10.4) {\textbf{Stress protocol.} 12 long prompts, 300 calls back to back.};
\node[box=toolgreen, text width=31mm, align=left, anchor=north west] (t2) at ([yshift=-1.5mm]t1.south west) {\textbf{Phone checker.} No root. Tests one, then two NPU processes.};
\node[box=toolgreen, text width=31mm, align=left, anchor=north west] (t3) at ([yshift=-1.5mm]t2.south west) {\textbf{Race-free answer test.} Do changes recur or are they one-offs?};
\end{tikzpicture}}
\caption{The paper on one page. (a) The same prompt gives the same answer on CPUs, GPUs and other vendors' NPUs, but can flip on the Hexagon NPU at default settings, and repeats again with our fix. (b) In llama.cpp the variation sits at two hand-offs inside each HMX matrix multiply. (c) The toolkit we build and evaluate, with two fixes, a risk model, NDGuard and device tests.}
\label{fig:system}
\Description{A three-panel overview diagram. Panel a contrasts three cases: other processors give the same answer A twice, the Hexagon NPU at its default gives A and then B, and the fix gives A twice. Panel b shows the CPU sending work to the NPU, where a DMA engine copies weights into on-chip memory, four HVX threads dequantize them, the HMX unit multiplies, and HVX threads copy the output, with the two hand-offs marked as where the race strikes. Panel c shows the toolkit: two fixes, the risk model equation with a sketch of risk rising with temperature, NDGuard as a proxy between the app and the runtime that sends a canary prompt twice every 20 calls and applies a remedy when the answers differ, and three device tests.}
\end{figure*}

\section{Introduction}
\label{sec:intro}
Small language models now run on the neural processing units (NPUs) of phones. Software built on them assumes that greedy decoding gives the same answer every time the same prompt is sent. Benchmarks report a
single pass, agents log, replay or cross-check decisions, and engineers debug on that assumption. For one request at a fixed shape, GPU
work supports it. A forward pass repeats exactly, and answers change mainly when the batch around a request
changes~\cite{tm2025,cooper2026}.

We found that on Qualcomm's Hexagon NPU this belief fails, and nothing reports an error. Figure~\ref{fig:teaser} shows the clearest
case. We sent 100 GSM8K questions ten times to one model on a Snapdragon 8 Elite. At llama.cpp's default settings the
accuracy of identical passes ranged from 13\,\% to 63\,\%. With one setting changed it was 72\,\% every time. About half of the
default replies collapsed into @ tokens. The replies that did not break scored 0.72, the same as with the fix, so the fix restores the
model's answers rather than improving them. The harder part is silent. On the Snapdragon 8 Gen 3 we never saw a broken reply, yet
identical passes scored between 0.64 and 0.67, and the same question got a right and a wrong answer that both read well
(Figure~\ref{fig:example}).

It is not one runtime's bug, and it needs no stress. In ordinary use about one in 40 of our monitoring agent's replies changed between identical
runs on both chips. Qualcomm's own runtime, Genie, changed answers when the chip was hot, and Google's LiteRT when two processes shared
the NPU. The same LiteRT model family on a MediaTek NPU never changed, and
neither did the CPUs, GPUs, Apple's Neural Engine, Intel's NPU or AMD's NPU under the same tests.

Why has nobody noticed? The conditions that make it worse are the normal ones. An agent sends a long prompt and calls the model
again and again, so the chip warms up within a few calls~\cite{xiao2024pockets,tummalapalli2026}. A quick test or a demo does the
opposite. It sends a short prompt once to a cool chip, and there answers repeat.

What causes it? We traced the llama.cpp case. Inside each HMX matrix multiply, vector threads (HVX threads) hand data to each other and
to the matrix unit (HMX), and with more than one thread a thread sometimes reads a block before another unit has finished writing it. This is a data race, not a valid change in the order of additions. Without the extra threads, the backend
returned the default's own most common answer bit for bit, and almost every changed answer was a one-off corruption of it. Assigning
hot and cool blocks of calls at random showed that heat makes the race more likely.

We then built a toolkit and evaluated each part on hardware (Figure~\ref{fig:system}c). It answers four practical questions. \emph{Can it be prevented?} Two fixes remove it. \emph{When
is it likely?} A risk model predicts how often calls change from the chip temperature. \emph{Has it started right now?} NDGuard, a
proxy, sends one of the agent's own prompts twice every 20 calls and, when the two answers differ, applies a remedy (Fix A on llama.cpp). \emph{Does my device have it?}
A stress protocol answers this in about 30 minutes per runtime.

\smallskip\Needspace{5\baselineskip}\noindent\textbf{Contributions.}
\begin{itemize}[leftmargin=*,itemsep=0pt,topsep=1pt,parsep=0pt]
\item \textbf{Measurement.} To our knowledge, the first study of whether a phone NPU gives the same answer to the same request at
temperature 0, which earlier NPU studies assumed. It covers three Hexagon generations, three runtimes on one NPU and four other vendors, with every
experiment registered before its first call (\S\ref{sec:problem}).
\item \textbf{Cause.} A data race at two hand-offs inside llama.cpp's HMX multiply, shown by ablations and a race-versus-reordering
test (\S\ref{sec:cause}).
\item \textbf{Toolkit.} Two fixes (Fix A at 6--10\,\% cost on three generations), a risk model that held on held-out runs, NDGuard, which detects the race and applies a fix, and device
tests, each evaluated end to end (\S\ref{sec:design}).
\item \textbf{Consequences.} Single benchmark passes can misrank settings, right answers turn wrong silently, and an agent's decisions
change unless checked layers own them (\S\ref{sec:conseq}).
\end{itemize}

\section{Background}
\label{sec:background}
\textbf{The Hexagon NPU.} Qualcomm's NPU grew out of the Hexagon digital signal processor~\cite{codrescu2014}. It combines scalar cores, vector
units (HVX) shared by several hardware threads, a matrix unit (HMX), a fast on-chip memory (VTCM) and a DMA engine that copies data into
it, fused into one block since 2020~\cite{qcomwp2024}. CPU and NPU caches are not coherent. The CPU sends work through a shared-memory
queue and software flushes caches by hand~\cite{codrescu2014,hao2026}. We test v73 (Snapdragon 8 Gen 2), v75 (8 Gen 3) and v79 (8 Elite).

\textbf{Three runtimes.} \emph{llama.cpp's Hexagon backend} is open source and runs GGUF files through its own HVX and HMX code. The
number of HVX threads is a user setting (4 by default on v75, 6 on v79). \emph{Genie}, Qualcomm's runtime, runs AI Hub exports on
closed QNN kernels. \emph{LiteRT-LM}, Google's runtime~\cite{runtimes}, runs Google-compiled models through a vendor library with no
NPU setting for the app. All three use fixed shapes and quantized weights, and none promises repeatable output.

\textbf{One HMX matrix multiply in llama.cpp.} In Figure~\ref{fig:system}b, the DMA engine copies a chunk of 4-bit weights into VTCM, HVX
threads dequantize them into 16-bit tiles and convert the activations, one queue thread runs the HMX job, and HVX threads copy the
result back to memory. HMX is used only for multiplies with more than four rows, so it runs while the prompt is processed, not during
decoding. The thread count only changes how the element-wise steps are split, since HMX adds each output tile in a fixed order. With one
thread the steps run on the calling thread, with more they go to a pool of workers.

\textbf{When can greedy decoding change?} Floating-point addition is not associative, so another order of additions can change the
last bits, and that changes the reply only where the two most likely tokens are almost tied~\cite{yuan2025}. Following Schl\"ogl et
al.~\cite{schlogl2023}, inference is \emph{deterministic} if the same input on the same device always gives the same output, and
\emph{consistent} if it does on every device. This paper is about determinism, meaning one chip, one setting and repeated calls.

\section{Methodology}
\label{sec:method}
\begin{figure}[t]
\centering
\includegraphics[width=\columnwidth]{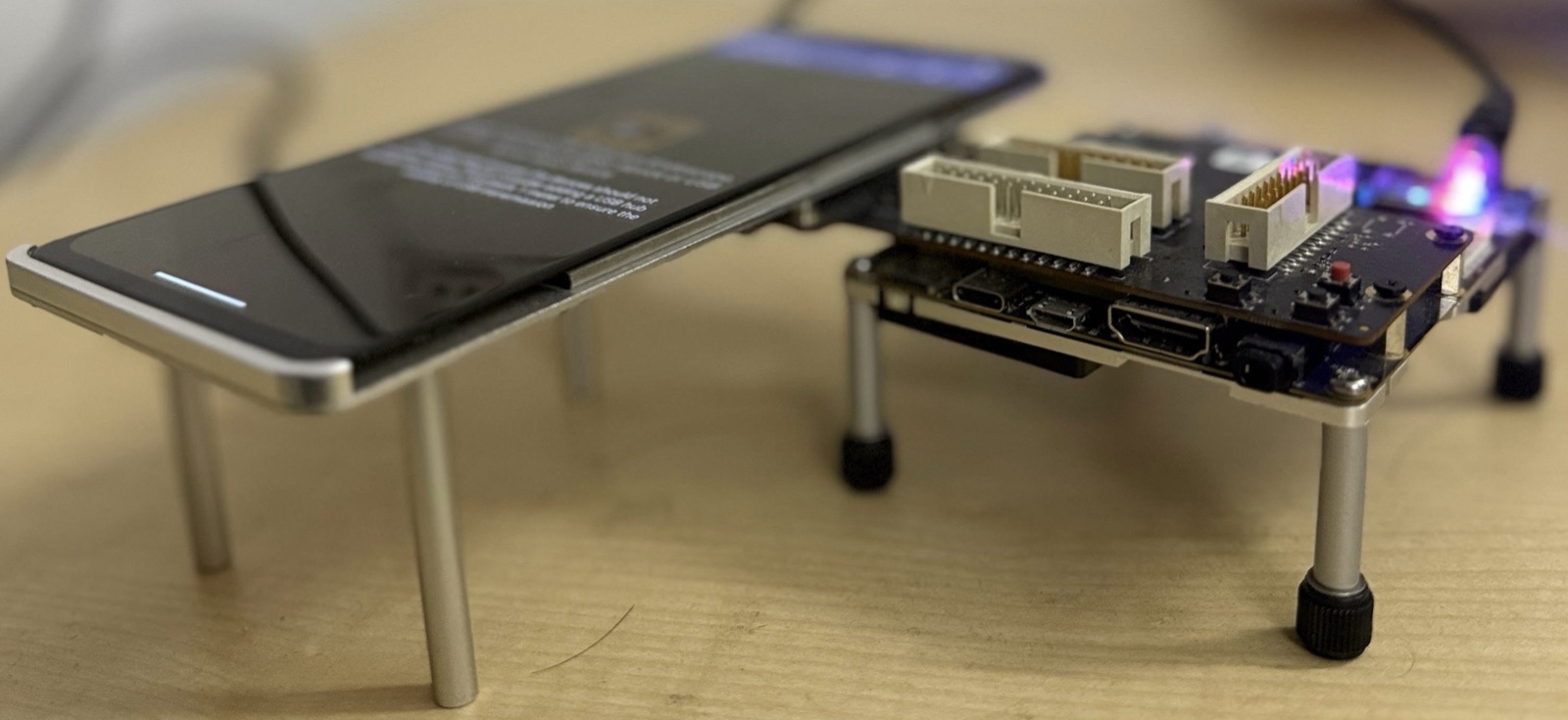}
\caption{A Qualcomm QIDK board with the Snapdragon 8 Elite (Hexagon v79), used for our 8 Elite tests.}
\label{fig:board}
\Description{Photo of the Qualcomm QIDK development board on a desk: a phone-sized display unit on metal legs, attached to a circuit board with connectors and a power cable.}
\end{figure}
\textbf{Devices and software.} We used two Qualcomm QIDK development boards (Snapdragon 8 Gen 3 with Hexagon v75 and 8 Elite with v79, Figure~\ref{fig:board}) and a
OnePlus Open phone (8 Gen 2, v73), with llama.cpp (b11371 and master a49db739f), Qualcomm's Genie (QAIRT 2.33.2 and 2.45), and
Google's LiteRT-LM (0.17.1 and 0.20.0), and for comparison a MediaTek Dimensity 9500 phone, AMD's XDNA 2 and Intel's
NPUs, and an Apple M5 (\appx{app:stack} lists every device, runtime version and model file).

\textbf{Workloads.} We used our own agent, standard public benchmarks and a stress protocol. (i) The prompts of a monitoring
agent for an industrial boiler, about 1,000 tokens each, in sets of 20, 100 and 200. The plant data are synthetic. (ii) Long prompts
of 50 to 2,500 tokens cut from the FaultExplainer~\cite{khan2025} prompts for the Tennessee Eastman process, a standard benchmark of
process monitoring~\cite{downs1993}. (iii) Standard benchmarks, namely 100 GSM8K questions~\cite{cobbe2021} with worked answers, 300 MMLU
questions~\cite{hendrycks2021} with one-letter answers, perplexity on 100 chunks of 512 tokens of WikiText-2~\cite{merity2017},
and 20 games of the agent benchmark ALFWorld~\cite{shridhar2021}. (iv) Our stress protocol, which sends 12 long prompts of 1,400 and 2,500
tokens as token ids in 300 calls back to back in one server session.

\textbf{Why we test long prompts on a warm chip.} Long prompts and a warm chip are how an on-device model is normally used, not a
corner case. An agent sends its instructions, tool list and retrieved context with every call (ours about 1,000 tokens,
FaultExplainer's up to 2,500), and it calls the model again and again (ours every 5 seconds), so the chip warms up. On the Snapdragon
8 Gen 3, a few consecutive inference runs already trigger thermal throttling, within one or two runs with long
prompts~\cite{xiao2024pockets}, and in sustained phone inference thermal management, not peak compute, is the main
constraint~\cite{tummalapalli2026}. The stress protocol is this use, compressed. \S\ref{sec:heat} shows that a short test on a cool chip is exactly where the race
stays hidden.

\textbf{What we count as changed.} Each call is compared with a reference answer for its prompt, which is the session's most common answer or
a fixed configuration's answer, as stated. The \emph{record} is the generated token ids with the exact bits of the top-20
log-probabilities. The \emph{reply} is the text. A call is \emph{changed} if it differs from the reference, and a prompt \emph{varies}
if it gets two different results. About one record change in six or seven also changes the text. We compare runtimes by the text.

\textbf{Controls.} We decoded greedily with a fixed seed, turned the prompt cache off, and pinned the chat template's date line
(changing only that line changed about one reply in five, and the boards' clocks reset on reboot). Every arm started after at least
10 minutes idle and below 35 to 42\,\textdegree C, in palindromic order (A B B A). Every model file was checked by SHA-256 on the
device, and a server counted as on the NPU only if its startup log showed every layer offloaded.

\textbf{Registration and energy.} Before the first call of every experiment we committed its arms and order, number of calls, cooling
rule, measure, reading rule (for example, \emph{the fix holds} if no prompt varies in either pass), our guess and its limits. This covers more than
150 runs, one shown in full in \appx{app:prereg}. Runs stopped by a watchdog, a USB drop or a power cut are reported as void, not
repaired, and analyses done after the fact are labelled \emph{post hoc}. Energy is the boards' fuel-gauge reading, logged every 100\,ms
and reported per call as read.

\section{A Measurement Study of NPU Nondeterminism}
\label{sec:problem}

\subsection{Only the Qualcomm NPU varies}\label{sec:onlyqc}
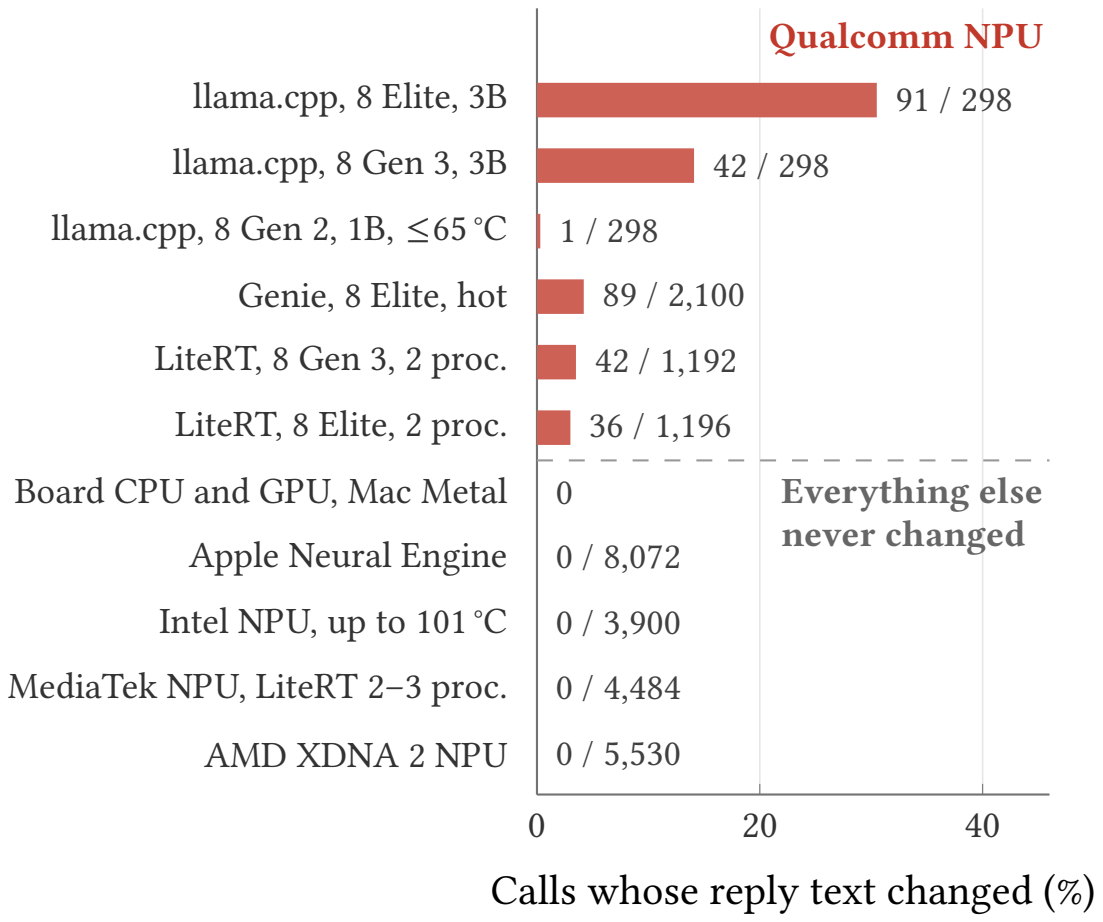
\begin{figure}[t]
\centering
\begin{tikzpicture}
\begin{axis}[nd, scale only axis, width=0.40\columnwidth, height=5.2cm, xbar, bar width=6.5pt, bar shift=0pt, xmin=0, xmax=46,
  xlabel={Calls whose reply text changed (\%)}, ymajorgrids=false, xmajorgrids, axis y line*=none, ytick style={draw=none},
  ytick={1,...,11}, yticklabels={{AMD XDNA 2 NPU},{MediaTek NPU, LiteRT 2--3 proc.},{Intel NPU, up to 101\,\textdegree C},{Apple Neural Engine},{Board CPU and GPU, Mac Metal},{LiteRT, 8 Elite, 2 proc.},{LiteRT, 8 Gen 3, 2 proc.},{Genie, 8 Elite, hot},{llama.cpp, 8 Gen 2, 1B, $\le$65\,\textdegree C},{llama.cpp, 8 Gen 3, 3B},{llama.cpp, 8 Elite, 3B}},
  ymin=0.4, ymax=12.4, point meta=explicit symbolic, nodes near coords, every node near coord/.append style={font=\scriptsize, color=black!75, anchor=west}, clip=false]
\addplot[fill=racered!80, draw=none] coordinates {(30.5,11)[91 / 298]  (14.1,10)[42 / 298]  (0.3,9)[1 / 298]  (4.2,8)[89 / 2,100]  (3.5,7)[42 / 1,192]  (3.0,6)[36 / 1,196]};
\addplot[fill=ctrlgray, draw=none] coordinates {(0,5)[0]  (0,4)[0 / 8,072]  (0,3)[0 / 3,900]  (0,2)[0 / 4,484]  (0,1)[0 / 5,530]};
\draw[black!40, dashed] (axis cs:0,5.5) -- (axis cs:46,5.5);
\node[ndnote, anchor=north east, text=racered, font=\scriptsize\bfseries] at (axis cs:46,12.3) {Qualcomm NPU};
\node[ndnote, anchor=north east, text=black!60, font=\scriptsize\bfseries] at (axis cs:46,5.35) {Everything else\\never changed};
\end{axis}
\end{tikzpicture}
\vspace{-2mm}
\caption{Only runtimes on the Qualcomm NPU (red) changed answers. Every other path (grey) changed none. Labels give changed / total calls under sustained, phone-like load (llama.cpp under the stress protocol, Genie when hot, LiteRT with two processes).}
\label{fig:runtimes}
\Description{Horizontal bars: llama.cpp 8 Elite 30.5 percent, 8 Gen 3 14.1, 8 Gen 2 0.3, Genie 4.2, LiteRT 3.5 and 3.0. CPU, GPU, Apple Neural Engine, Intel NPU, MediaTek NPU and AMD NPU 0.}
\end{figure}

Is it the runtime or the chip? We ran each runtime under the load a phone sees when an agent runs on it for a while (long prompts, back to back, on a chip that
warms up, and for LiteRT a second app on the NPU) and counted the calls
whose reply text changed (Figure~\ref{fig:runtimes}).
llama.cpp's Hexagon backend changed 31\,\% of calls on the 8 Elite and 14\,\% on the 8 Gen 3 under the stress protocol, and far
fewer on the 8 Gen 2 phone (1 of 298), a retail phone that ran the smaller 1B model and stayed below 65\,\textdegree C. Smaller
models and cooler chips change less (Table~\ref{tab:models}, \S\ref{sec:heat}). Genie changed 89 of about 2,100 stress calls on the 8 Elite, 88 of them above
85\,\textdegree C. When we ran two Genie processes whose calls overlapped in time, 140 of 142 calls changed, against 0 of 144 when
we ran them one after another. On the 8 Gen 3, Genie changed only 1
of about 1,800 calls. LiteRT held with one process, hot and cool (0 of 598), but changed with two, 65 and 49 of 598 calls from a cool start on the
8 Gen 3 and 16 and 14 on the 8 Elite (hot runs in Figure~\ref{fig:runtimes}), and on the 8 Gen 3 its newest stack still varied (5 of 1,196). Nothing else changed under the same tests.
LiteRT on a MediaTek NPU, with the same model family compiled by Google for that chip, held in every tier with two and three processes
(0 of 4,484 calls), and so did the board CPUs and GPUs, Apple's Metal GPU,
the Apple Neural Engine (0 of 8,072 calls, including maximum load), Intel's NPU (0 of 3,900, including a median of
101\,\textdegree C and two processes) and AMD's XDNA 2 NPU (0 of 5,530, including 500-token answers and up to eight clients queued on one server, and two processes could not run there, as every call timed out in the NPU's command queue).

\finding{1}{On every runtime we tested on Qualcomm's NPU, identical requests can return different answers, each under its own
trigger (llama.cpp at its default, Genie when hot or overlapping, LiteRT with two processes). Every non-Qualcomm path repeated
exactly, including the same LiteRT model family on a MediaTek NPU.}

\subsection{Ordinary use and long prompts}
It does not take a stress test to see it. From here on we focus on llama.cpp, whose code we can read and change.
Table~\ref{tab:often} lists what its default did to ordinary work. Our monitoring agent (about 1,000-token prompts, short answers, cooling pauses, no stress) changed its reply on 2.4\,\% of ticks
on the 8 Gen 3 and 2.1\,\% on the 8 Elite. On the 8 Elite, 100 agent prompts sent three times each returned a different reply text on 17 to 18 of them. Longer answers cross more near ties, so they change more often. One-letter MMLU answers changed on 2
to 4 of 300 questions, while 256-token GSM8K answers moved accuracy. Under the stress protocol the changed share rose five- to
fifteen-fold.

\begin{figure}[t]
\centering
\begin{tikzpicture}
\begin{axis}[nd, width=\columnwidth, height=4.0cm, xmode=log, log basis x=10, xmin=40, xmax=3000, ymin=-0.05, ymax=1.18,
  xlabel={Prompt length (tokens, log scale)}, ylabel={Bit-identical share}, xtick={50,100,200,500,1000,2500},
  xticklabels={50,100,200,500,1000,2500}, ytick={0,0.5,1}, clip=false,
  legend style={at={(0.02,0.05)}, anchor=south west}]
\fill[softgreen!70] (axis cs:40,-0.05) rectangle (axis cs:110,1.05);
\fill[softred!60] (axis cs:700,-0.05) rectangle (axis cs:3000,1.05);
\node[ndnote, anchor=south, text=toolgreen!70!black, font=\scriptsize\bfseries, align=center] at (axis cs:67,1.05) {Short test prompts};
\node[ndnote, anchor=south, text=racered, font=\scriptsize\bfseries, align=center] at (axis cs:1450,1.05) {Agent and document prompts};
\addplot[npublue, line width=1.1pt, mark=*, mark size=1.5pt] coordinates {(50,1)(75,1)(110,1)(160,0.5)(230,0.5)(330,0.5)(480,0.333)(700,0)(1000,0)(1400,0)(1900,0)(2500,0)};
\addplot[fixorange, line width=1.1pt, dashed, mark=square*, mark size=1.4pt] coordinates {(50,1)(75,1)(110,1)(160,0.833)(230,0.833)(330,0.578)(480,0.167)(700,0)(1000,0)(1400,0)(1900,0)(2500,0)};
\legend{Pass A, Pass B (reverse order)}
\draw[-{Stealth[length=1.4mm]}, black!60] (axis cs:1000,0.42) -- (axis cs:1000,0.06);
\node[ndnote, anchor=south, text=black!70, align=center] at (axis cs:1000,0.42) {Our agent's\\prompts};
\end{axis}
\end{tikzpicture}
\vspace{-2mm}
\caption{Short prompts (up to 110 tokens) always repeated bit for bit, and prompts of agent length (700 tokens or more) never did. Six source prompts cut at 12 lengths, run twice with pass B in reverse order (8 Gen 3, three HVX threads, registered).}
\label{fig:length}
\Description{Bit-identical share by prompt length: 1 up to 110 tokens, falling through 160 to 480 tokens, 0 from 700 tokens. The short region is shaded green and labelled short test prompts, the long region red and labelled agent and document prompts.}
\end{figure}
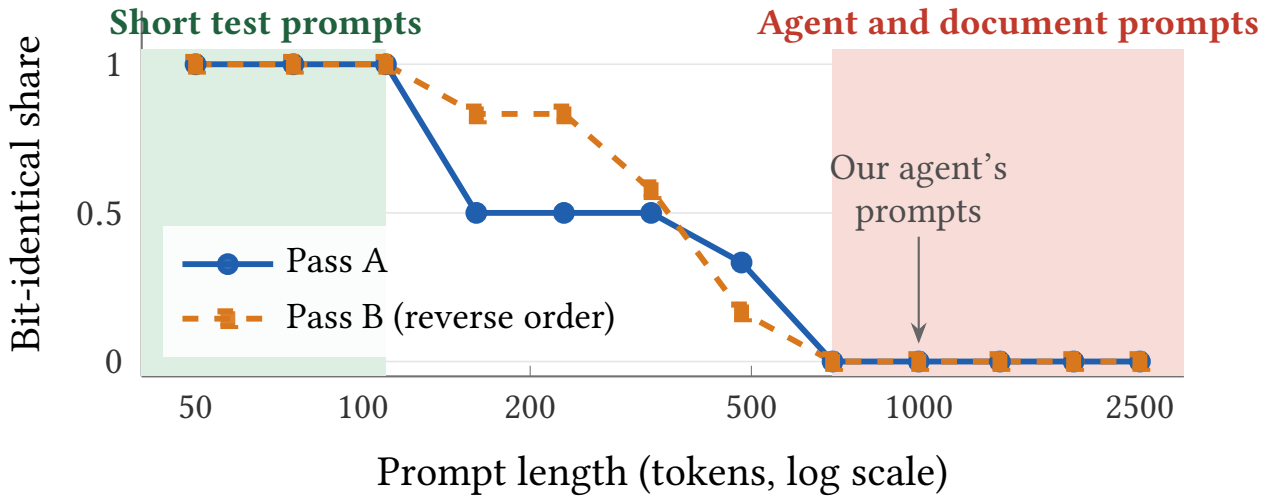

Long prompts are the ones at risk. We cut six source prompts at twelve lengths and repeated each on the 8 Gen 3
(Figure~\ref{fig:length}). Prompts of up to 110 tokens were always bit-identical, and no prompt of 700 tokens or more was. Short test
prompts sit in the safe zone. A real agent's prompts sit where every prompt varies.

Other models vary too. With the 20 agent prompts repeated five times, 3 of 6 further models varied at the default on the
8 Gen 3 (those above 1.5\,B parameters) and 5 of 6 on the 8 Elite (Table~\ref{tab:models}).

\begin{table}[t]
\caption{Ordinary agent work changes about 2\,\% of replies, and the stress protocol 14 to 31\,\% of calls. llama.cpp at its default threads (4 on v75, 6 on v79), reply text unless stated.}
\label{tab:often}
\footnotesize
\begin{tabular}{@{}>{\raggedright\arraybackslash}p{3.0cm}>{\raggedright\arraybackslash}p{2.2cm}>{\raggedright\arraybackslash}p{2.3cm}@{}}
\toprule
Workload & 8 Gen 3 (v75) & 8 Elite (v79) \\
\midrule
Monitoring agent, 18 episodes & 86 / 3,560 ticks (2.4\,\%) & 73 / 3,555 (2.1\,\%) \\
MMLU, 300 questions & 4 answers change & 2 change \\
GSM8K, identical passes & Accuracy 0.64--0.67 & 0.13--0.63 \\
Stress protocol, 300 calls & 42 / 298 (14\,\%) & 91 / 298 (31\,\%) \\
\midrule
Prompt cache on vs off, 20 prompts (not the race, the same every run, prompt sets differ by cell) & NPU 7 / 20, CPU 10 / 20 & NPU 1 / 20, CPU 10 / 20 \\
\bottomrule
\end{tabular}
\end{table}

\begin{table}[t]
\caption{Five of six further models vary on at least one chip, and Fix B removes the variation in all six. Entries count the prompts that vary, of 20 agent prompts sent 5 times each (registered).}
\label{tab:models}
\footnotesize
\begin{tabular}{@{}lrrr@{}}
\toprule
Model & v75 default & v79 default & Fix B, both chips \\
\midrule
Qwen3-0.6B & 0 & 0 & 0 \\
Llama 3.2 1B & 0 & 6 & 0 \\
Qwen2.5-1.5B & 0 & 12 & 0 \\
SmolLM2-1.7B & 2 & 20 & 0 \\
gemma-2-2b & 12 & 18 & 0 \\
Qwen2.5-3B & 20 & 19 & 0 \\
\bottomrule
\end{tabular}
\end{table}

\finding{2}{The variation is present in ordinary use (about one agent reply in 40). Long prompts, which are normal for agents and
assistants, make it far more frequent.}

\subsection{Heat and short tests}
\label{sec:heat}
\begin{figure}[t]
\centering
\begin{tikzpicture}
\begin{groupplot}[group style={group size=2 by 1, horizontal sep=1.05cm}, nd, height=4.2cm]
\nextgroupplot[width=0.47\columnwidth, ybar, bar width=9pt, bar shift=0pt, ymin=0, ymax=112, ylabel={Changed calls (\%)},
  title={(a) Heat at random}, xtick={1,2,3.4,4.4}, xticklabels={Hot,Cool,Hot,Cool}, xmin=0.4, xmax=5.0, clip=false,
  ytick={0,25,50,75,100}]
\addplot[fill=racered!80, draw=none, ndval, nodes near coords style={yshift=6pt}, error bars/.cd, y dir=both, y explicit, error bar style={black!60}]
  coordinates {(1,84.8) +- (0,5.3) (3.4,97.1) +- (0,1.6)};
\addplot[fill=npublue!55, draw=none, ndval, nodes near coords style={yshift=6pt}, error bars/.cd, y dir=both, y explicit, error bar style={black!60}]
  coordinates {(2,73.3) +- (0,6.4) (4.4,88.1) +- (0,2.9)};
\node[ndnote, anchor=north, font=\scriptsize\bfseries] at (axis cs:1.5,-21) {8 Elite};
\node[ndnote, anchor=north, font=\scriptsize\bfseries] at (axis cs:3.9,-21) {8 Gen 3};
\nextgroupplot[width=0.56\columnwidth, xmin=0, xmax=100, ymin=-0.02, ymax=1.02, title={(b) Fresh server, cool chip},
  xtick={10,30,50,70,90}, xticklabels={{1--20},{},{41--60},{},{81--100}}, ytick={0,0.5,1}, xlabel={Calls since start},
  ylabel={Equal to race-free answer}, clip=false]
\fill[softgreen!70] (axis cs:0,-0.02) rectangle (axis cs:20,1.02);
\node[ndnote, anchor=north west, text=toolgreen!70!black, align=left] at (axis cs:21,0.99) {A short test\\sees only this};
\foreach \c in {v75_S165_D_a,v75_S152_D_a,v75_S152_D_b,v75_S152_W_a,v75_S152_W_b,v75_S165_ACT_a,v75_S165_UNL_a}{
  \edef\temp{\noexpand\addplot[npublue!25, thin, forget plot] table[x=mid, y=\c] {figures/onset.dat};}\temp}
\foreach \c in {v79_S136_D_a,v79_S136_D_b,v79_S138_D_a,v79_S138_D_b}{
  \edef\temp{\noexpand\addplot[fixorange!30, thin, forget plot] table[x=mid, y=\c] {figures/onset.dat};}\temp}
\addplot[npublue, line width=1.3pt, mark=*, mark size=1.4pt] table[x=mid, y=mean_v75] {figures/onset.dat};
\addplot[fixorange, line width=1.3pt, mark=square*, mark size=1.4pt] table[x=mid, y=mean_v79] {figures/onset.dat};
\node[ndnote, anchor=west, text=fixorange!90!black, font=\scriptsize\bfseries] at (axis cs:91,0.30) {8 Elite};
\node[ndnote, anchor=west, text=npublue, font=\scriptsize\bfseries] at (axis cs:91,0.06) {8 Gen 3};
\end{groupplot}
\end{tikzpicture}
\vspace{-2mm}
\caption{Heat makes it more frequent, and short tests miss it. (a) Hot blocks changed more calls on both chips (blocks assigned hot or cool at random in one session, registered, Wilson 95\,\% intervals). (b) The first 20 calls after a fresh start look clean. Share of calls equal to the fixed configuration's answer per block of 20, post hoc (thin lines show 7 arms on the 8 Gen 3 and 4 on the 8 Elite, thick lines their mean).}
\label{fig:heat}
\Description{Left: hot blocks have more changed calls than cool blocks on both chips (84.8 vs 73.3 percent, 97.1 vs 88.1 percent). Right: right after a start about 0.9 and 0.77 of calls give the race-free answer, falling to 0.03 and 0.3 within 60 calls.}
\end{figure}
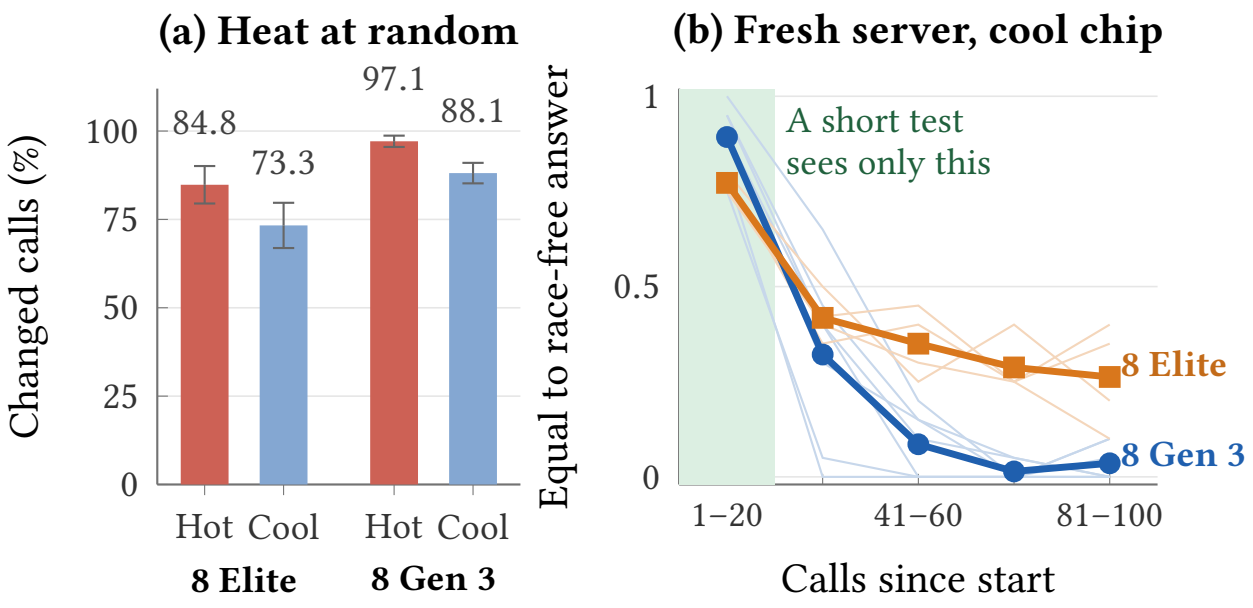

Is it the heat, or just a long session? The two rise together, so we assigned heat at random. In one server session, a coin fixed before the run decided
for each block of 12 calls whether it started at once (hot) or after the chip cooled to 45\,\textdegree C (cool). On the 8 Elite, 85\,\% of calls in hot blocks changed,
against 73\,\% in cool blocks ($p = 0.005$, one-sided Fisher test). On the 8 Gen 3 two earlier, smaller runs pointed the same way but were not
conclusive ($p = 0.042$ and $p = 0.116$, and the second read \emph{no heat effect} by its registered rule). We therefore sized a larger run
in advance for statistical power. It gave 97\,\% against 88\,\% ($p = 5 \times 10^{-8}$, Figure~\ref{fig:heat}a). Heat raises a rate that is already high. It does
not create the race, and at the default, restarting the server, which resets session age but not temperature, did not lower it. Why do short tests miss it? We started servers on a cooled chip
and compared each call with the fixed configuration's answer (Figure~\ref{fig:heat}b). Of the first 20 calls, 75\,\% to 100\,\% gave
that race-free answer.
Within 20 to 60 calls almost none did on the 8 Gen 3, and a quarter to a half on the 8 Elite.

\finding{3}{Heat causes more changes on both chips, shown by random assignment. A fresh server on a cool chip looks clean for its
first 20 or so calls, so a short test passes a backend that varies in normal, sustained use.}

\subsection{Quantization versus the race}
\label{sec:quant}
You may ask why a race matters when quantization already changes answers. We measured both on the same 80 agent prompts on the
8 Gen 3, at temperature 0, for five models, in a registered design. \emph{Quantization} is how often the 4-bit (Q4\_0) file answers
differently from the 16-bit file of the same model (the 8-bit file where 16-bit could not run). \emph{The race} is how often the 4-bit
file at its default threads answers differently from the same file on one thread, the setting with no race. We compared the reply text
and the agent's top diagnosis, which is what an engineer acts on (the per-model figure, the design, the date-fixed Llama re-runs
and the 8 Elite repeat are in \appx{app:quant}).

\emph{Quantization changes the words far more.} It changed 74 to 80 of 80 prompts in four models and 21 in Gemma, against 4 to 20 for the race, a
gap larger than the statistical uncertainty in every model, as on GPUs~\cite{du2026}. \emph{Neither often changes the diagnosis.} At
most 10 of 80 prompts changed it with 4-bit weights and 4 with the race. The one exception, Qwen2.5 0.5B (69 of 80 with 4-bit weights), is not a
real one. Its 16-bit file always put the first candidate on top and its 4-bit file the second, so it picks a position, not a cause. \emph{The race is not a 4-bit problem.} It
appeared with 8-bit files (2 to 28 of 80 replies) and 16-bit files (0 to 4).

\emph{The two are different kinds of problem.} A weight format is chosen once and then gives the same answer every time, so a team can
test it, approve it and rely on it. The race changes answers after that test, so the test can pass today and the next run can differ.
Quantization is a question of accuracy, and the race a question of whether the same answer comes back, which is what testing, audits and safety
reviews assume.

This was the mildest case we measured, two short runs from a cool chip. In four models the two default runs agreed and differed only
from the one-thread answer, a slightly different computation (\S\ref{sec:fixes}), a difference that a fresh 8 Elite session reproduced
for four of the five files we re-ran. Only the 3B changed between its runs (11 of 80). That is why Llama 1B shows 0 in Table~\ref{tab:models}, which
counts only disagreeing default runs, and 7 in \appx{app:quant}. Sustained, hot use raises the rate (\S\ref{sec:heat}).

\finding{4}{Switching to 4-bit weights changes the wording of far more replies than the race does, and neither often changes the
diagnosis. But a weight format is fixed and can be tested once. The race changes answers after the test has passed.}

\subsection{Averages and weight formats}\label{sec:averages}
The usual checks do not catch it. Perplexity, the standard check of a model's numbers, agreed within 0.01\,\% between default and fixed runs on five models, although in
some runs the per-chunk values differed (in up to 38 of 100), because averages cancel the changes out. Nor is it a 4-bit artifact. The 3B model
with 8-bit weights varied on 20 of 20 prompts on both chips, and on the 8 Gen 3 so did a community Q4\_0 file and a Q4\_K\_M file
(572 of 596 calls changed in each). A 16-bit (F16) Gemma 3 1B file looked quiet at the default on the 8 Elite but varied when started
hot (4 and 9 of 20 prompts against 1 and 0 cool), so the race does not need dequantization of packed weights. The slower F16 file has
more timing slack.

\finding{5}{Perplexity and other averages hide the problem. Every weight format we tested varies, so the format is not
the cause.}

\subsection{Sampling does not hide it}
\label{sec:sampling}
\begin{figure}[t]
\centering
\begin{tikzpicture}
\begin{axis}[nd, width=\columnwidth, height=3.7cm, ybar, bar width=7pt, ymin=0, ymax=25.5, 
  ylabel={Prompts changed (of 20)}, ytick={0,5,10,15,20}, xtick={1,...,4}, xmin=0.5, xmax=4.5, xtick style={draw=none},
  xticklabels={{Temp 0.3},{Temp 0.8},{Temp 1.2},{Temp 0.8, no trunc.}}, xticklabel style={font=\scriptsize},
  nodes near coords, every node near coord/.append style={font=\scriptsize, color=black!75, anchor=south, inner sep=1pt},
  area legend, legend style={at={(0.5,1.03)}, anchor=south, legend columns=3, /tikz/every even column/.append style={column sep=6pt}},
  clip=false]
\draw[black!45, line width=0.8pt, dashed] (axis cs:0.5,20) -- (axis cs:4.5,20);
\node[font=\scriptsize, text=black!60, anchor=south west] at (axis cs:0.52,20.1) {Without the fix every prompt varied in its tokens};
\addplot[fill=racered!85, draw=none, bar shift=-8pt] coordinates {(1,11) (2,12) (3,15) (4,8)};
\addplot[fill=racered!45, draw=none, bar shift=0pt] coordinates {(1,12) (2,12) (3,10) (4,8)};
\addplot[fill=toolgreen, draw=toolgreen, line width=1.6pt, bar shift=8pt,
  every node near coord/.append style={text=toolgreen!70!black, font=\scriptsize\bfseries}] coordinates {(1,0) (2,0) (3,0) (4,0)};
\legend{{Default, run a},{Default, run b},{Fix A, both runs}}
\end{axis}
\end{tikzpicture}
\vspace{-2mm}
\caption{Sampling does not hide the race. At every setting the default changed the reply text of 8 to 15 of 20 prompts, and Fix A
changed none (8 Gen 3, Llama 3.2 3B, 20 agent prompts $\times$ 5, seed 42, registered).}
\label{fig:sampling}
\Description{Grouped bars for four sampling settings. Default run a and run b, prompts whose reply text changed: temperature 0.3, 11 and 12. Temperature 0.8, 12 and 12. Temperature 1.2, 15 and 10. Temperature 0.8 without truncation, 8 and 8. Fix A: 0 in every setting. A dashed line at 20 marks that without the fix every prompt varied at the token level.}
\end{figure}
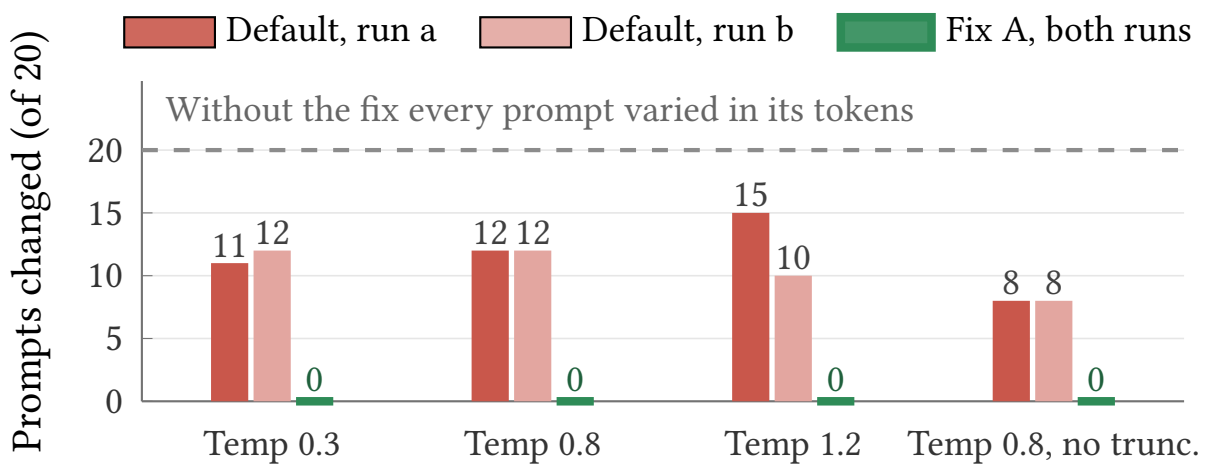

Apps often sample with a temperature above 0, and the race still matters there. Teams that want repeatable sampled answers fix the
seed, and with the same logits and seed sampling is as repeatable as greedy decoding. The race changes the logits, so the seed no
longer helps. On the 8 Gen 3 with the 3B model, our 20 agent prompts sent 5 times each with seed 42, at four registered settings
(temperature 0.3, 0.8 and 1.2 with the default top-k and top-p truncation, and 0.8 without truncation, Figure~\ref{fig:sampling}),
every prompt varied at every setting without the fix, and the reply text changed on 8 to 15 of the 20 prompts. With Fix A
(\S\ref{sec:fixes}) none varied, so no setting we tried hides the race.

\section{Root Cause Analysis in llama.cpp}
\label{sec:cause}
What in llama.cpp's Hexagon backend changes the answers? We rule out common explanations, change one part at a time, and test
whether it is a race or a valid reordering.

\subsection{Ruled-out explanations}
It is not low precision, one faulty operation or a missing barrier. For each line of Figure~\ref{fig:ablation}c we
registered a contrast, and the result ruled it out on the same files. Precision is not
the cause, since with one HVX thread every Llama 3.2 3B call was bit-identical on both chips. No single operation is either. Every backend operation checked on
its own, including the largest 4-bit multiply, changed 0 of 5,250 cases, and one multiply repeated 500 times was always identical. The
race needs the whole model graph. Nor is a missing memory barrier, the usual cause of a race. A full barrier at every
hand-off between the HVX threads and HMX (58 instead of 29), or only the most likely missing one (after each HMX job, before the
threads read its result), still varied, the second on 20 of 20 prompts.

\subsection{What triggers the race}
So what does decide it? We changed one part of the backend at a time and measured the share of calls equal to the race-free answer
(Figure~\ref{fig:ablation}). \emph{HMX.} HMX takes a multiply only above four rows. With a micro-batch of 4 rows every call was
bit-identical, with 5 every call varied, on both chips, and moving the multiply off HMX removed the variation on the 8 Elite. Of the
first differences, 99.5\,\% begin while the prompt is processed, when HMX runs. \emph{Threads.} The bit-identical share fell as we added HVX
threads and never rose (Figure~\ref{fig:ablation}a). The safe count is 1 on v75 and 3 on v79 for Llama 3.2 3B. \emph{Layers.} On the
8 Gen 3 the feed-forward multiplies carry the race. Fixing only them gave 100\,\% of calls equal to the full fix's answer, fixing only
the attention projections left every prompt varying (Figure~\ref{fig:ablation}b). On the 8 Elite both are involved. \emph{Steps.}
Running one step of every HMX multiply on one thread (Figure~\ref{fig:ablation}b) raised the race-free share from 20\,\% to 84\,\% for
dequantization and 53\,\% for the output copy. Activation conversion changed little, and dequantization plus output copy removed the
race on both chips. These are exactly the steps in which one thread observes that the DMA engine or HMX has finished and other threads
then read the result. In activation conversion each thread reads only its own data. \emph{Hand-offs.} One 100\,\textmu s wait before
the output copy removed the variation in 100-call sessions on the 8 Gen 3 (0 of 20 prompts in both passes) and nearly so on the 8 Elite
(0 to 3), while the same wait elsewhere did less or nothing. It works from about 80\,\textmu s on the 8 Gen 3, but leaks over long warm sessions on the 8 Elite
(71 of 596 calls changed), so a wait is a probe, not a fix.

\begin{figure*}[t]
\centering
\begin{tikzpicture}[baseline=(current bounding box.north)]
\begin{groupplot}[group style={group size=2 by 1, horizontal sep=1.2cm}, nd, height=3.0cm]
\nextgroupplot[width=0.235\textwidth, xmin=0.7, xmax=6.3, ymin=-5, ymax=108, xtick={1,...,6}, xlabel={HVX threads},
  ylabel={Bit-identical (\%)}, title={(a) More threads, more changes}, clip=false]
\fill[softgreen!60] (axis cs:0.7,-5) rectangle (axis cs:1.25,108);
\addplot[npublue!70, line width=0.9pt, densely dashed, mark=o, mark size=1.6pt, mark options={solid, fill=white}] coordinates {(1,97)(2,100)(3,100)(4,83)};
\addplot[racered!70, line width=0.9pt, densely dashed, mark=square, mark size=1.5pt, mark options={solid, fill=white}] coordinates {(1,100)(2,100)(3,100)(4,100)(5,82.5)(6,9)};
\addplot[npublue, line width=1.2pt, mark=*, mark size=1.3pt] coordinates {(1,100)(2,85)(3,39.5)(4,0)};
\addplot[racered, line width=1.2pt, mark=square*, mark size=1.2pt] coordinates {(1,100)(2,100)(3,100)(4,98)(5,62)(6,0.25)};
\node[font=\scriptsize, text=npublue, anchor=west] at (axis cs:4.15,8) {v75};
\node[font=\scriptsize, text=racered, anchor=west] at (axis cs:5.25,100) {v79};
\nextgroupplot[width=0.48\textwidth, ybar, bar width=10pt, bar shift=0pt, ymin=0, ymax=118, xmin=0.4, xmax=8.6,
  title={(b) Which part needs one thread (v75)}, ylabel={Equal to fix (\%)}, xtick={1,...,8},
  xticklabels={{None},{Act.\\conv.},{Weight\\deq.},{Output\\copy},{All\\three},{None},{Atten-\\tion},{Feed-\\forward}},
  xticklabel style={align=center, font=\scriptsize}, ytick={0,50,100}, clip=false]
\addplot[fill=ctrlgray!70, draw=none, ndval] coordinates {(1,20)(6,17)};
\addplot[fill=npublue!45, draw=none, ndval] coordinates {(2,31)(7,31)};
\addplot[fill=npublue, draw=none, ndval] coordinates {(3,84)(4,53)};
\addplot[fill=toolgreen, draw=none, ndval] coordinates {(5,100)(8,100)};
\draw[black!35, dashed] (axis cs:0.4,100) -- (axis cs:8.6,100);
\draw[black!30] (axis cs:5.5,0) -- (axis cs:5.5,112);
\node[font=\scriptsize, text=black!60] at (axis cs:3,-70) {One step of every multiply};
\node[font=\scriptsize, text=black!60] at (axis cs:7,-70) {One kind of multiply};
\end{groupplot}
\end{tikzpicture}\hfill
\begin{minipage}[t]{0.305\textwidth}\vspace{0pt}\scriptsize\raggedright
{\centering\footnotesize\textbf{(c) Ruled out (registered)}\par}\vspace{1pt}
\setlength{\tabcolsep}{4pt}\renewcommand{\arraystretch}{1.0}
\begin{tabular*}{\linewidth}{@{}l@{\extracolsep{\fill}}l@{}}
\toprule
\textbf{Candidate} & \textbf{Result} \\
\midrule
Precision, format & Identical on 1 thread \\
One operation & 0 / 5,250 and 0 / 500 \\
Memory barrier & Still varies \\
Task run twice & Never seen \\
Fusion, batching & No change \\
Session age & No change on restart \\
Upstream \#30067 & Still varies \\
Date line & Other effect, pinned \\
\bottomrule
\end{tabular*}
\end{minipage}
\vspace{-1mm}
\caption{The variation needs several HVX threads and sits in two steps of the HMX multiply (registered, 20 agent prompts $\times$ 5, two passes).
(a) Bit-identical calls as HVX threads grow. Blue v75, red v79, solid Llama 3.2 3B, dashed Qwen3 1.7B (its 97\,\% at one thread on v75
is one first call per session, the same in every session). (b) Calls equal to the fix's answer with one step of every multiply, or one
kind of multiply, on one thread. All three steps, or the feed-forward multiplies alone, give it. (c) Explanations ruled out by registered contrasts (\S\ref{sec:cause}).}
\label{fig:ablation}
\Description{Three panels. Left: bit-identical share falls as HVX threads increase for two models on two chips. Middle: share equal to the fix when one step runs on one thread: none 20, activations 31, dequantization 84, output copy 53, all three 100 percent. Right: none 17, attention 31, feed-forward 100 percent.}
\end{figure*}

\finding{6}{The variation needs HMX, more than a safe number of HVX threads, and the prompt pass. It sits mainly in the feed-forward
multiplies, at the hand-off of dequantized weights and before the output copy.}

\subsection{A race, not a reordering}
Do more threads change the answer by validly reordering additions, or by letting a thread read data before it is ready? The code
argues against the first. Inside an HMX multiply the threads only split element-wise steps, and HMX adds each tile in a fixed order.
So do the data. A valid reordering would give calls that agree with each other and differ from the fixed configuration. Instead,
38\,\% to 40\,\% of default calls on the agent prompts are bit-identical to the fixed answer, which is the default's most common one,
and nearly every other call is a one-off. Across eight data sets, 1,342 of 1,344 changed calls never recur exactly, log-probabilities
included (\appx{app:extra}). The
corruptions are tiny (a median of 0.0004 nats at the first differing token) and change a reply only at near ties. Of the points
where two replies split, 91\,\% had a gap below 0.1 nats between the two most likely tokens, against 16\,\% of all positions. So the full records almost never repeat, but
the changed token sequences fall into a few alternatives that recur across days and chips.

\finding{7}{The default has one stable answer per prompt, the fix returns it exactly, and each change is a unique small corruption of
it. This is the signature of a data race, not of a valid reordering.}

\subsection{What our probes could not see}\label{sec:probes}
We have not observed the race at the level of one instruction, because every probe that could see the late write also changes the timing. A
probe that checked every output tile found no wrong copy in 793,810 tiles, while the variation dropped with the probe in place. One
documented barrier instruction~\cite{hexprm} (\texttt{dmsyncht}) made the server abort on the first prompt on both chips, so we could
not test it. Genie and LiteRT ship as closed binaries, so we report only their triggers, not whether they share llama.cpp's cause.

\section{The NDGuard Toolkit}
\label{sec:design}\label{sec:eval}
What can a developer do about it? Our findings point to four needs. A developer needs a low-cost fix that returns the model's own answer, a way to know when the risk is high, a way to
notice the problem in closed runtimes while it happens, and a test for new devices. We built one tool for each
(Figure~\ref{fig:system}c), under two rules. A tool must not change the application, and it must not hide a change it cannot remove. We evaluated each tool with registered runs.

\subsection{Prevent with two fixes}
\label{sec:fixes}
Finding~6 points to a direct remedy, which is to take the extra threads out of the HMX multiply. \emph{Fix A} runs only the HMX matrix
multiplies on one HVX thread and leaves every other operation on the default threads. It is a one-line change in the multiply's thread split,
switched on by an environment variable and released as a one-patch kit on llama.cpp b11371 (\appx{app:code}). Because the threads only
split element-wise steps (\S\ref{sec:background}), it does not change the arithmetic and returns the default's own race-free answer
bit for bit (Finding~7). It avoids the race rather than repairing the hand-offs.

\emph{Fix B} needs no code change at all. It sets the existing HVX thread setting to the fewest threads that stay safe for the
whole model (the safe count of \S\ref{sec:cause}), so anyone can apply it today on the stock build. Its answers repeat exactly.
They differ from the default's, but the difference is fixed, like choosing another weight format (\S\ref{sec:quant}). Fix A is the
choice when the default's own answer must be kept, and Fix B when a patched build cannot be installed.

Table~\ref{tab:fix} compares the two fixes with the alternatives we tried. Fix A removed the variation on all three Hexagon
generations at 1.06 to 1.10$\times$ the time of a call on short prompts, about 2\,\% over 300-call sessions on the 8 Elite and up to about 20\,\% on
cool 2,500-token prompts. Fix B, which needs no rebuild, also held everywhere, on all three generations and in all six further models on both chips
(Table~\ref{tab:models}). On the 8 Elite it cost only 7--12\,\% extra time and used 13\,\% less energy than the default. On the
8 Gen 3, where it drops to one thread, it cost 1.6--2.1$\times$. A partial cap (HMX threads at 3) left 18 of 18 prompts varying on the 8 Elite. A wait before the output copy leaks there. Re-asking
risky replies and majority votes cost 20\,\% to 3$\times$ and do not remove the race.

\begin{table}[t]
\caption{Only the two fixes and admitting requests one at a time remove the variation. Capping threads, waiting, re-asking and voting do not do so reliably (registered). \emph{Removes it} means no prompt varies in either pass. Time and energy are per call, relative to the default on the same chip, and energy is the boards' fuel-gauge reading, as read.}
\label{tab:fix}
\scriptsize
\setlength{\tabcolsep}{2.5pt}
\begin{tabular}{@{}>{\raggedright\arraybackslash}p{0.27\columnwidth}>{\raggedright\arraybackslash}p{0.30\columnwidth}>{\raggedright\arraybackslash}p{0.19\columnwidth}>{\raggedright\arraybackslash}p{0.18\columnwidth}@{}}
\toprule
Mitigation & Removes it? & Time & Energy \\
\midrule
\textbf{Fix A}, HMX multiplies on 1 thread & \textbf{Yes} on v73, v75, v79 & v73 1.10, v75 1.06, v79 1.06$\times$ & v75 1.07--1.11$\times$, v79 1.01--1.32$\times$ \\
\textbf{Fix B}, fewest threads (1 on v75, 3 on v79) & \textbf{Yes} on v73, v75, v79, but a different answer & v75 1.6--2.1$\times$, v79 1.07--1.12$\times$ & v75 1.85--1.90$\times$, v79 0.87$\times$ \\
\textbf{Admit requests one at a time} (two clients, one two-slot server) & \textbf{Yes} on the NPU and on a laptop CPU (0 of 392 replies changed on each, against 7 and 6 at once) & Same throughput & -- \\
HMX threads capped at 3 & No (v79, 18 / 18 vary) & -- & -- \\
100\,\textmu s wait before output copy & In 100-call sessions, leaks over 300 warm calls (v79) & 1.17 / 1.20$\times$ & v75 1.13--1.16$\times$ \\
Re-ask the riskiest 20\,\% & No (catches 25--91\,\%) & 1.20$\times$ & $\approx$1.2$\times$ \\
Majority vote of 3 & No & 3$\times$ & $\approx$3$\times$ \\
\bottomrule
\end{tabular}
\end{table}

\textbf{Where Fix A holds.} Under every condition that made the default worse, Fix A changed no call. This held under background CPU load (0 of
596), at all four sampling settings of Figure~\ref{fig:sampling}, on prompts up to 2,500 tokens, with 8-bit and 16-bit weights and with
the community Q4\_0 and Q4\_K\_M files (0 of 596 each, against 572 at the default). Hot and back to back it changed 0 of 596 calls for
the 3B, Qwen3-1.7B and Llama 3.2 1B on the 8 Gen 3 (against 571, 497 and 427), 0 of 596 for the 3B on the 8 Elite (against 553) and
no token on the 8 Gen 2 phone (against 20). With Llama 3.1 8B, our largest model, it gave one answer per prompt at about 5\,\% extra
time. In the monitoring
agent it changed 0 of 3,560 ticks, against 81 in its paired default run (a separate run from the 86 of Table~\ref{tab:often}). We found one case it does not cover. When two clients
send requests at the same time to one server with two slots, answers still vary (16 to 20 of 20 prompts on the 8 Gen 3), while one
client on the same server repeats. Admitting the two clients' requests one at a time removed it at the same throughput, on the NPU and on a laptop CPU
with no NPU alike (Table~\ref{tab:fix}). Serving two requests in one batch can change an answer by itself, so part of this case is
not the NPU race.

\textbf{The fix is cheaper per correct answer.} On the 8 Elite the default spends 1.43$\times$ the time and 1.53$\times$ the energy of
Fix A per correct GSM8K answer, because broken replies waste whole calls.

\subsection{Predict with a risk model}
What if a fix cannot be applied? Then the question is when answers are likely to change, for example to schedule cooling or to
re-check results from a hot period. Because sustained use warms the chip, this is about normal operation. The mechanism suggests the inputs. A
wait at the output hand-off gives the late write more time to land, and heat seems to erode that slack. Before fitting, we fixed the
form of the model as
\begin{equation}
P(\text{call changes}) = \sigma\!\left(a + b\,\frac{T - 60}{10} - c\,\frac{\text{wait}}{100}\right),
\label{eq:risk}
\end{equation}
where $\sigma$ is the logistic function, $T$ the CPU temperature at the call in \textdegree C, and wait a delay inserted before the
output copy in microseconds. The wait term tests the mechanism. In deployment no wait is inserted and the model reduces to temperature
alone. We fit $a$, $b$, $c$ on one run of each chip.

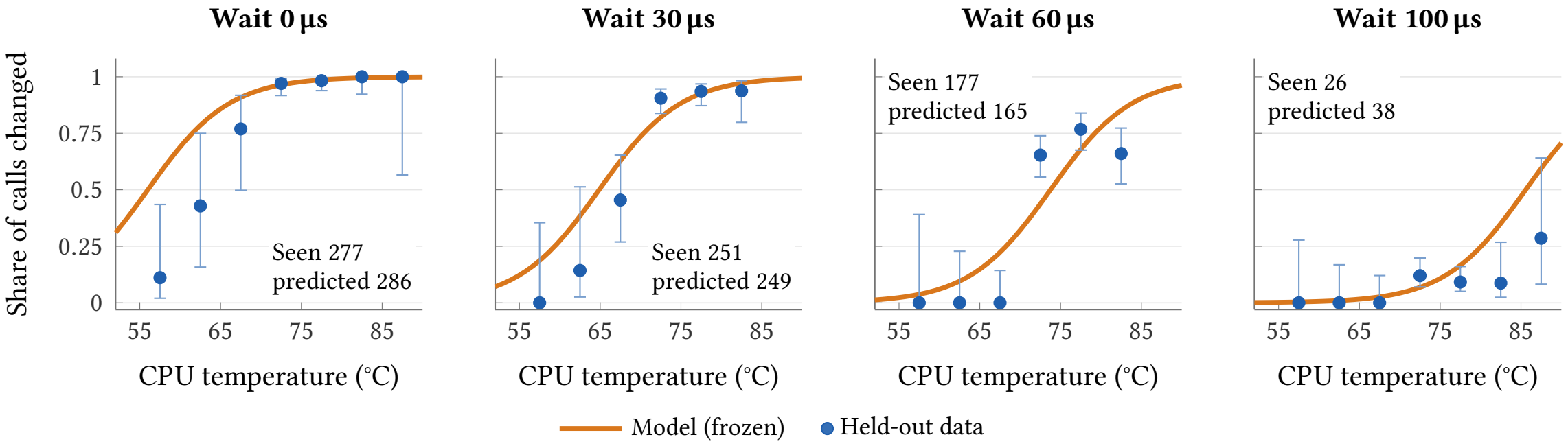
\begin{figure*}[t]
\centering
\begin{tikzpicture}
\begin{groupplot}[group style={group size=4 by 1, horizontal sep=0.7cm, y descriptions at=edge left}, nd,
  width=0.255\textwidth, height=4.0cm, xmin=52, xmax=90, ymin=-0.03, ymax=1.08, xtick={55,65,75,85},
  ytick={0,0.25,0.5,0.75,1}, xlabel={CPU temperature (\textdegree C)}, clip=false]
\nextgroupplot[title={Wait 0\,\textmu s}, ylabel={Share of calls changed},
  legend to name=risklegend, legend columns=2, legend style={/tikz/every even column/.append style={column sep=8pt}}]
\addplot[fixorange, line width=1.3pt, domain=52:90, samples=41] {1/(1+exp(-(\mlA + \mlB*(x-60)/10 - \mlC*0/100)))};
\addplot[npublue, only marks, mark=*, mark size=1.6pt, x filter/.expression={\thisrow{wait}==0 ? x : nan}, error bars/.cd, y dir=both, y explicit, error bar style={npublue!60}]
  table[x=Tmid, y=share, y error minus=errminus, y error plus=errplus] {figures/marginlaw_bins.dat};
\legend{Model (frozen), Held-out data}
\node[ndnote, anchor=south east, fill=white] at (rel axis cs:0.98,0.04) {Seen 277\\predicted 286};
\nextgroupplot[title={Wait 30\,\textmu s}]
\addplot[fixorange, line width=1.3pt, domain=52:90, samples=41] {1/(1+exp(-(\mlA + \mlB*(x-60)/10 - \mlC*30/100)))};
\addplot[npublue, only marks, mark=*, mark size=1.6pt, x filter/.expression={\thisrow{wait}==30 ? x : nan}, error bars/.cd, y dir=both, y explicit, error bar style={npublue!60}]
  table[x=Tmid, y=share, y error minus=errminus, y error plus=errplus] {figures/marginlaw_bins.dat};
\node[ndnote, anchor=south east, fill=white] at (rel axis cs:0.98,0.04) {Seen 251\\predicted 249};
\nextgroupplot[title={Wait 60\,\textmu s}]
\addplot[fixorange, line width=1.3pt, domain=52:90, samples=41] {1/(1+exp(-(\mlA + \mlB*(x-60)/10 - \mlC*60/100)))};
\addplot[npublue, only marks, mark=*, mark size=1.6pt, x filter/.expression={\thisrow{wait}==60 ? x : nan}, error bars/.cd, y dir=both, y explicit, error bar style={npublue!60}]
  table[x=Tmid, y=share, y error minus=errminus, y error plus=errplus] {figures/marginlaw_bins.dat};
\node[ndnote, anchor=north west, fill=white] at (rel axis cs:0.03,0.96) {Seen 177\\predicted 165};
\nextgroupplot[title={Wait 100\,\textmu s}]
\addplot[fixorange, line width=1.3pt, domain=52:90, samples=41] {1/(1+exp(-(\mlA + \mlB*(x-60)/10 - \mlC*100/100)))};
\addplot[npublue, only marks, mark=*, mark size=1.6pt, x filter/.expression={\thisrow{wait}==100 ? x : nan}, error bars/.cd, y dir=both, y explicit, error bar style={npublue!60}]
  table[x=Tmid, y=share, y error minus=errminus, y error plus=errplus] {figures/marginlaw_bins.dat};
\node[ndnote, anchor=north west, fill=white] at (rel axis cs:0.03,0.96) {Seen 26\\predicted 38};
\end{groupplot}
\end{tikzpicture}\\[-0.5mm]
\pgfplotslegendfromname{risklegend}
\vspace{-1mm}
\caption{Hotter calls change more, and a longer wait moves the curve to the right, as the mechanism predicts (risk model on held-out
data, 8 Gen 3, registered). Points show the share of changed calls in 5\,\textdegree C bins of the second pass, which the model never saw
(Wilson 95\,\% intervals). Lines show Equation~\ref{eq:risk} with constants frozen from the first pass ($a = 0.80$, $b = 2.0$, $c = 5.9$).
Boxes give the changed calls of 298 in each held-out arm.}
\label{fig:risk}
\Description{Four panels for waits of 0, 30, 60 and 100 microseconds: the share of changed calls rises with temperature and falls with wait, and the fitted curves pass through the held-out points.}
\end{figure*}

\textbf{Held-out runs.} On the 8 Gen 3 we ran 300 calls at each of four waits (0, 30, 60 and 100\,\textmu s), from a cool start into
the hot plateau, twice in palindromic order, fitted Equation~\ref{eq:risk} on the first pass and predicted the second
(Figure~\ref{fig:risk}). The fit gave $a = 0.80$, $b = 2.0$ and $c = 5.9$, with the signs the mechanism predicts, and all four held-out
arms fell inside the band fixed in advance (the larger of two standard deviations and 15 calls). We observed 26 against 38 predicted
changed calls of 298 at 100\,\textmu s, 177 against 165 at 60, 251 against 249 at 30 and 277 against 286 at 0\,\textmu s. On the 8 Elite
the same form held on its second pass in all four arms with its own constants ($a = -1.61$, $b = 1.01$, $c = 3.67$), and heat counts about
half as much there.

\textbf{New sessions and the next day.} The frozen 8 Gen 3 model held on a new session, every arm within 10 calls of the prediction. A
new 8 Elite session held only in part, with three arms close and one off. The temperature-only version, which is what deployment uses,
was fitted on one day and predicted a session at least 12 hours later, and every day-2 bin with at least 20 calls fell inside the band on
both chips (for example 204 observed against 198 predicted at 60\,\textdegree C on the 8 Gen 3, \appx{app:risk}).

\textbf{Ablations.} Temperature and wait together beat either one alone, and the prompt's identity adds nothing
(Table~\ref{tab:detect}). Shuffling temperatures within each arm lowered the area under the curve from 0.918 to 0.836, so the
temperature term carries real information. The constants are per chip. The 8 Gen 3 model ranked 8 Elite calls well (AUC 0.835) but
predicted the wrong counts. Model size did not predict a new model's risk (of two bands fixed in advance from size, one held on both
chips and one did not), so it has to be measured.

\begin{table}[t]
\caption{Temperature and wait together predict best, and the prompt's identity adds nothing. Each row fits the risk model with those inputs on pass a and scores it on the 1,192 calls of pass b (8 Gen 3, post hoc). Lower Brier and log loss and higher AUC are better.}
\label{tab:detect}
\scriptsize
\setlength{\tabcolsep}{3pt}
\begin{tabular}{@{}lrrr@{}}
\toprule
Inputs & Brier & Log loss & AUC \\
\midrule
Wait only & 0.131 & 0.422 & 0.846 \\
Temperature only & 0.210 & 0.611 & 0.655 \\
\textbf{Temperature + wait} & \textbf{0.106} & \textbf{0.347} & \textbf{0.918} \\
Temperature + wait + prompt (19 indicators) & 0.106 & 0.345 & 0.919 \\
\bottomrule
\end{tabular}
\end{table}

\subsection{Detect and fix with NDGuard}\label{sec:eval-guard}
Where llama.cpp can be patched, always-on Fix A is the simpler choice, at 6 to 10\,\%, about the cost of the 10\,\% of extra calls one canary pair adds. NDGuard is for runtimes that cannot be patched, such as Genie and LiteRT, when the deployer can still apply a remedy. It detects first and then intervenes, so changed replies reach the application until its first differing check. NDGuard is a
proxy between the application and the runtime that speaks the same OpenAI-style API, so the application does not change. Before every
block of 20 calls it sends a fixed canary prompt twice and compares the answers. By Finding~7, while the race is off a prompt has one
answer, so the pair agrees. While it is on, each call can be corrupted in its own way, so the pair can differ.

The decision logic is small and the same for every runtime (\appx{app:code} lists it). We used it unchanged in front of LiteRT,
a runtime we cannot modify, and it switched in every run (below). If the pair is equal, NDGuard
serves the block. If it differs, NDGuard applies a remedy and checks again, and a pair that still differs is logged as a false alarm or
failed remedy, with no further switch. Only the remedy depends on the runtime. For llama.cpp it is a restart with Fix A, two warm-up calls
and a check of the startup log that the fix is on (it refuses to switch on a build without the fix). For LiteRT, whose trigger is a second NPU process, it is stopping that process, and for Genie, running calls one at a time. One canary pair adds 2 calls per 20 (10\,\%). Three canaries find the race sooner and add
30\,\%.

\begin{figure}[t]
\centering
\begin{tikzpicture}
\begin{groupplot}[group style={group size=2 by 1, horizontal sep=0.45cm, y descriptions at=edge left}, nd, width=0.58\columnwidth,
  height=4.0cm, xmin=0.6, xmax=5.4, ymin=-1, ymax=21.5, xtick={1,...,5}, xlabel={Block of 20 calls}, ytick={0,5,10,15,20}]
\nextgroupplot[title={8 Gen 3}, ylabel={Changed calls per block},
  legend to name=guardlegend, legend columns=3, legend style={font=\scriptsize, /tikz/every even column/.append style={column sep=5pt}}]
\addplot[racered, line width=1.4pt, mark=*, mark size=1.6pt] table[x=block, y expr=(\thisrow{v75_D_a}+\thisrow{v75_D_b})/2] {figures/guard.dat};
\addplot[npublue, line width=1.2pt, mark=square*, mark size=1.5pt] table[x=block, y expr=(\thisrow{v75_G1_a}+\thisrow{v75_G1_b})/2] {figures/guard.dat};
\addplot[toolgreen, line width=1.2pt, dashed, mark=triangle*, mark size=1.9pt] table[x=block, y expr=(\thisrow{v75_G3_a}+\thisrow{v75_G3_b})/2] {figures/guard.dat};
\legend{No guard, NDGuard with 1 canary, 3 canaries}
\nextgroupplot[title={8 Elite}]
\addplot[racered, line width=1.4pt, mark=*, mark size=1.6pt] table[x=block, y expr=(\thisrow{v79_D_a}+\thisrow{v79_D_b})/2] {figures/guard.dat};
\addplot[npublue, line width=1.2pt, mark=square*, mark size=1.5pt] table[x=block, y expr=(\thisrow{v79_G1_a}+\thisrow{v79_G1_b})/2] {figures/guard.dat};
\addplot[toolgreen, line width=1.2pt, dashed, mark=triangle*, mark size=1.9pt] table[x=block, y expr=(\thisrow{v79_G3_a}+\thisrow{v79_G3_b})/2] {figures/guard.dat};
\node[ndnote, anchor=south, text=toolgreen!70!black] at (axis cs:3.5,2.2) {After the switch, 0};
\end{groupplot}
\end{tikzpicture}\\[-0.5mm]
\pgfplotslegendfromname{guardlegend}
\vspace{-2mm}
\caption{With NDGuard, changes stop at the switch and stay at zero. Without it, the race grows after the first block. Changed calls per
block of 20 on llama.cpp (mean of two passes), compared with the fix's answer (registered runs, per-block counts computed post hoc
from the stored runs).}
\label{fig:guard}
\Description{Two line charts. Without the guard changed calls rise from about 3 to 20 per block on the 8 Gen 3 and stay between 10 and 16 on the 8 Elite. With one or three canaries they fall to zero after the first or second block.}
\end{figure}
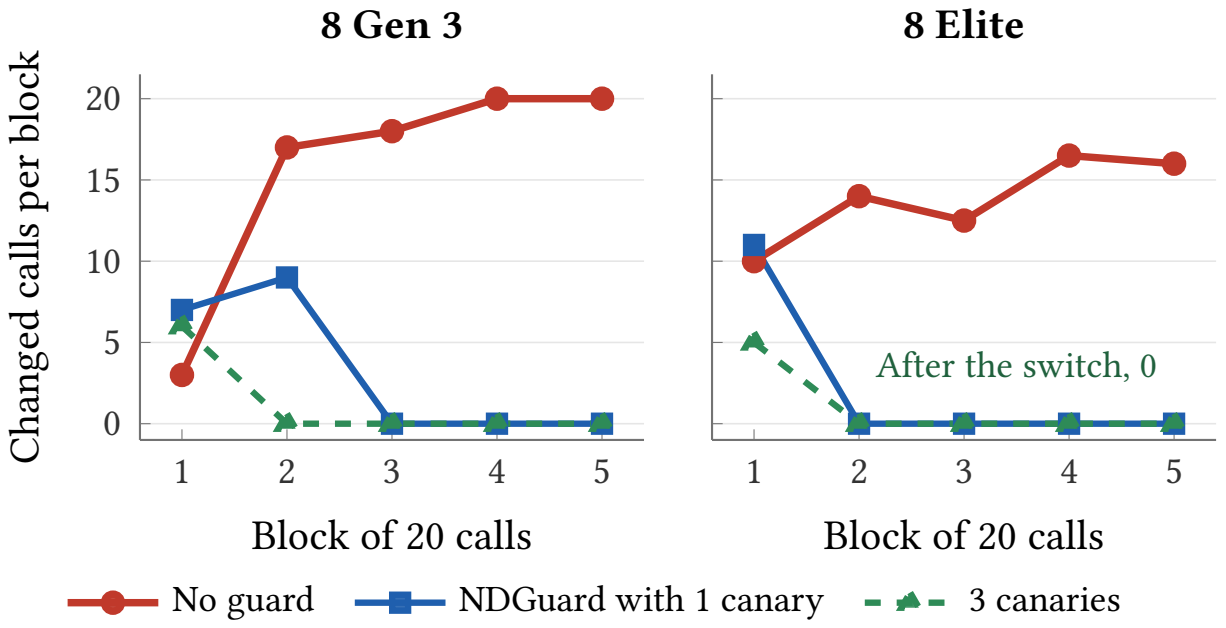

We ran NDGuard end to end with the released fix kit, five blocks of the 20 agent prompts per run (Figure~\ref{fig:guard}, every
setting in \appx{app:guard}). Once warm, the unguarded default changed 17 to 20 of 20 calls per block on the 8 Gen 3 and 10 to 17 on the 8 Elite.
One canary switched at the 2nd or 3rd check on the 8 Gen 3 and at the 2nd on the 8 Elite. Three canaries at the 1st or 2nd. After
every switch no prompt varied, and a server that already had the fix raised no false alarm in 10 checks on either chip. By our
registered rule (switch by the 2nd check and at most one prompt varying afterwards, in both passes), three canaries work on both chips,
and one canary works on the 8 Elite and is partial on the 8 Gen 3. Checks come late because a fresh server is calm at first (Finding~3). A second version, with the most race-prone prompt as canary and
a check when the chip first reaches 60\,\textdegree C, let one changed call through before a switch across four runs, against 44.

\textbf{A closed runtime.} We put the same decision code, unchanged, in front of LiteRT on the 8 Gen 3, with stopping the second
process as the remedy (unguarded, two processes varied 12 and 16 of 20 prompts). NDGuard switched in every guarded run, no prompt
varied after any switch, and with one process it raised no false alarm in 30 checks. It was later than in front of llama.cpp. One
canary switched at the 2nd and the 8th check (1 and 31 changed calls first), three at the 4th and the 3rd (7 and 2), so both read
partial. This is what LiteRT's low change rate predicts, not a fault in the logic. Only 62 of 800 unguarded calls (8\,\%) changed, so
a canary pair sees a change on about one check in five, and on one in two with three canaries. That predicts a first switch near the
5th and the 2nd check, and we observed 5.0 and 3.5 on average. Every canary call that changed was caught by its pair. NDGuard's decision code works unchanged in front of a
closed runtime. How quickly it reacts depends on how often that runtime changes answers (registered rerun, as the first run was
void because the watchdog stopped one arm). \textbf{Genie.} In front of Genie on the 8 Elite, where two overlapping processes changed 119 and 120 of 120 calls unguarded, the same
code switched at the first check in both runs. Afterwards one prompt varied in each run (1 of 120 calls), the rate of one Genie
process alone when hot, and with one process it raised no false alarm in 30 checks. \textbf{Watching the trigger.} Where the trigger
is known, NDGuard can also watch it instead of waiting for a canary. It polls for a second process holding the NPU and then runs calls
one at a time. In front of Genie this mode, with no canary, switched at the second check in both runs, letting the first block through
because it can act only once sharing has happened. Afterwards 1 and 2 prompts varied, so it reads \emph{partial}, with no false alarm
in 10 checks. Its trigger-watching mode for LiteRT has so far been tested only with simulated device output. The canary results for LiteRT above are live runs on the 8 Gen 3 board.

\subsection{Test any device}
Does a new device have the problem? A developer can find out in about 30 minutes per runtime. \emph{The stress protocol}
reproduces normal agent use in that time. It sends the 12 long prompts of \S\ref{sec:method} as token ids, so they are identical
on every device, 300 times back to back in one server session while the chip warms up. It logs the chip temperature and reports
changed calls at the record and text levels. \emph{The phone checker} screens an Android phone without root. It reads the
chip, NPU libraries and temperatures, copies a LiteRT runtime and model to the phone, confirms that calls run on the NPU, and tests one
and then two processes. \emph{The race-free-answer test} tells a race from a legitimate difference. If the default's changed calls
never recur and its most common answer equals a race-free configuration's, the variation is a corruption race. A few recurring
answers point instead to a choice between code paths~\cite{schlogl2023}. Figure~\ref{fig:runtimes} shows the
device tests' results, and \S\ref{sec:cause} applies the race-free-answer test.

\section{Implications for Benchmarks and Agents}
\label{sec:conseq}
So what does it break? That depends on what is read. Long answers and benchmark scores change often, while a decision made by checked
layers rarely changes.

\textbf{Benchmarks.} At the default, one benchmark pass cannot be trusted. One GSM8K pass on the 8 Elite can be off by $\pm 0.2$ in accuracy (Figure~\ref{fig:teaser}). If two
settings 10 points apart each had this pass-to-pass spread, comparing one pass of each would put them in the wrong order in 37\,\% of
cases (33 of the 90 ordered pairs of passes in \appx{app:gsm}, ties as half), and their means would differ by two standard errors only after 26 passes per side. This treats the two sessions' passes as interchangeable, though their means differ by about 12 points (0.30 and 0.42) and most of the spread is visibly broken replies. On the 8 Gen 3, gaps of 1 to 2 points were reversed in 6\,\% to
32\,\% of single-pass comparisons. With the fix, none were. Ten 7B models trained from different seeds differ by only 0.41 points on
GSM8K~\cite{madaan2024}, so one phone-NPU pass can be far noisier than researchers plan for.

\textbf{Silent wrong answers.} On the 8 Gen 3 none of the changed answers we saw was visibly broken. Of 54 differing GSM8K replies, 20
changed the final answer, and on 2 to 3 of 100 questions per data set identical calls gave both a right and a wrong answer
(Figure~\ref{fig:example}). Nothing flags them.

\begin{figure}[t]
\centering
\fbox{\begin{minipage}{0.95\columnwidth}\footnotesize
\textbf{Question.} John visits his parents twice a month. It takes him 2 hours to drive there at a speed of 70 mph. Considering the
round trip, how many miles a month does he drive when visiting his parents?\par\smallskip
\textbf{Call A.} \ldots Round-trip distance = 2 hours * 70 mph = 140 miles \textbf{(one way)}. Total round-trip distance = 140 miles
* 2 = 280 miles. Since John visits his parents twice a month \ldots \textbf{\#\#\#\# 560} \hfill \textcolor{toolgreen}{\textbf{Right}}\par\smallskip
\textbf{Call B.} \ldots Round-trip distance = 2 hours * 70 mph = 140 miles. Since John visits his parents twice a month, we multiply
the round-trip distance by 2: Total miles driven per month = 140 miles * 2 = 280 miles. \textbf{\#\#\#\# 280}\unskip\nobreak\hfil\penalty50\hskip1em\hbox{}\nobreak\hfill
\textcolor{racered}{\textbf{Wrong}}{\parfillskip=0pt\par}
\end{minipage}}
\caption{Two identical greedy calls on the 8 Gen 3 NPU (llama.cpp default, Llama 3.2 3B). Both are fluent, but Call B takes the one-way distance as the round trip (280, not 560).}
\label{fig:example}
\Description{Two model answers to the same GSM8K question. One includes "(one way)" and answers 560, the other omits it and answers 280.}
\end{figure}

\begin{figure}[t]
\centering
\begin{tikzpicture}
\begin{axis}[nd, scale only axis, width=0.50\columnwidth, height=3.1cm, xbar, bar width=6pt, xmin=0, xmax=100,
  xlabel={Ticks that differ between two identical runs}, ymajorgrids=false, xmajorgrids, ytick={1,2,3,4},
  ytick style={draw=none}, yticklabels={{Plant state (facts only)},{Recommended actions},{Published top cause},{Model reply text}},
  ymin=0.45, ymax=4.75, nodes near coords, every node near coord/.append style={font=\scriptsize\bfseries, color=black!75, anchor=west},
  legend style={at={(0.5,1.03)}, anchor=south, font=\scriptsize, draw=none, fill=none, legend columns=2,
  /tikz/every even column/.append style={column sep=6pt}, legend cell align=left}, area legend, clip=false]
\addplot[fill=npublue, draw=none, bar shift=3.6pt] coordinates {(86,4)(4,3)(4,2)(0,1)};
\addplot[fill=racered!80, draw=none, bar shift=-3.6pt] coordinates {(73,4)(0,3)(0,1)};
\legend{{8 Gen 3 (of 3,560)},{8 Elite (of 3,555)}}
\draw[-{Stealth[length=4pt]}, black!50, line width=0.6pt] (axis cs:22,3.66) -- (axis cs:22,3.18);
\node[ndnote, anchor=west, text=black!65] at (axis cs:24,3.42) {Gate + merge rule};
\node[ndnote, anchor=west, text=toolgreen, font=\scriptsize\bfseries] at (axis cs:30,2.45) {With a fix, 0 at every level};
\end{axis}
\end{tikzpicture}
\vspace{-2mm}
\caption{Checked layers stop almost every change, and with a fix none occur. Ticks of the monitoring agent that differ between two
identical runs at llama.cpp's default, from the model's reply down to the plant state (18 episodes run twice,
registered). The gate and merge rule stop 82 of 86 reply changes on the 8 Gen 3 and all 73 on the 8 Elite.}
\label{fig:agent}
\Description{Grouped horizontal bars. 8 Gen 3: model reply text 86, published top cause 4, recommended actions 4, plant state 0. 8 Elite: reply 73, top cause 0, no actions bar, plant state 0. With a fix every level is zero.}
\end{figure}
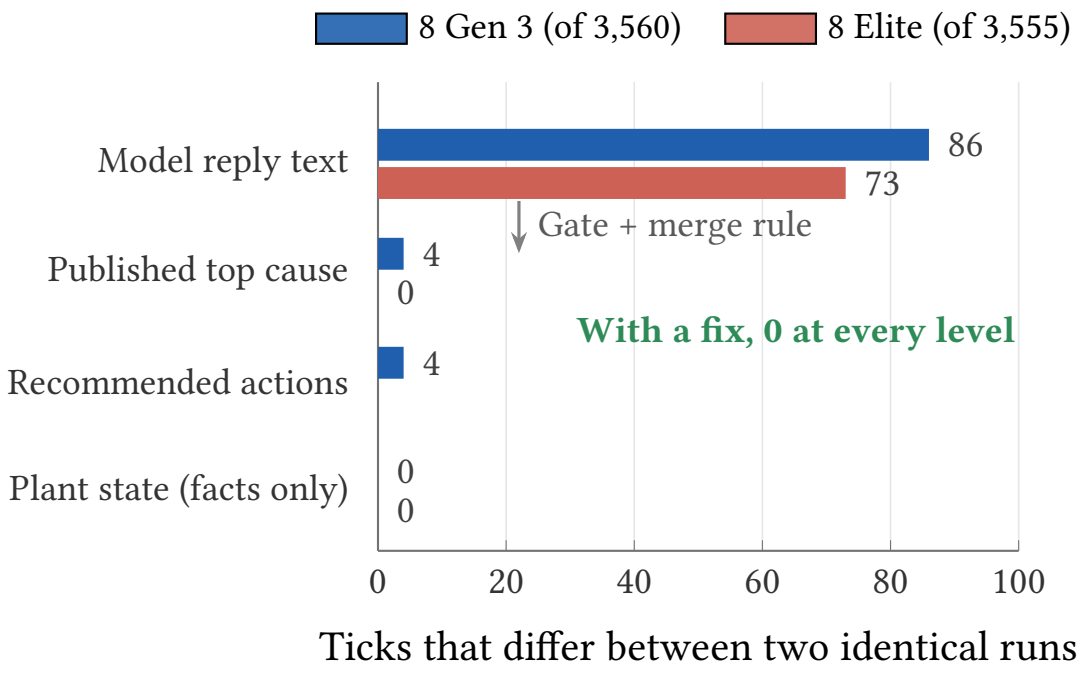

\textbf{Agents.} A changed reply rarely changes what an agent does when checked layers decide. Our monitoring agent for an industrial boiler turns about 4,300 sensor values into named facts every 5 seconds.
A retriever proposes causes, a belief layer scores them, the NPU model re-ranks them by citing fact identifiers, a gate rejects
citations of facts the code did not emit, and a merge rule limits how far the model can move the published top cause
(\appx{app:agent}). This is the workload of \S\ref{sec:method}, a 1,000-token prompt every few seconds for hours. We ran 18
episodes twice and compared them tick by tick (Figure~\ref{fig:agent}). At the default, the model's reply changed on 86 of 3,560 ticks
on the 8 Gen 3, the published top cause on 4 and the actions on 4 (on the 8 Elite 73 replies and no top cause). The plant state and escalation, computed from facts
alone, never changed. With a fix, nothing changed at any level on either chip. In the public agent benchmark
ALFWorld~\cite{shridhar2021}, default runs took different paths in 15 of 20 games on the 8 Gen 3 and 19 of 20 on the 8 Elite. With Fix A none did, so each game took one repeatable path. Success depends on the model, and the 3B model was too weak for these games and solved none in either setting.

The merge rule decides how far a change travels. Replaying the same recorded answers under five rules, the top cause differed on 13
ticks (4 flipping between right and wrong) when the model's top answer simply wins, on 7 with no flip under our deployed rule, and on
none when the model can only nudge the belief or break ties. Agents on phone NPUs should treat a model answer as evidence and let
checked, deterministic layers own the decision.

\section{Discussion and Limitations}
\label{sec:discussion}
\textbf{For runtime builders.} The llama.cpp race appears where one thread observes that the DMA engine or HMX has finished and others
then read the result. Work split across threads around an asynchronous engine needs an ordering guarantee on the reading side, or a
mode that keeps those reads on the observing thread, as Fix A does at 6 to 10\,\%. We found no Qualcomm
document that promises or rules out run-to-run repeatability. Qualcomm documents only that FP16 outputs can differ between chip
generations because the hardware changed the associativity of some computations~\cite{qnnhtp}, a statement about consistency, not
determinism. Vendors should state whether their NPU path is repeatable, and one app's NPU use should not silently change another's answers.

\textbf{For people who measure.} Test the way the model will be used, with real prompt lengths, and compare answers only after the chip is warm. Pin the chat template's date, check the tensor types of published Q4\_0 files and turn server caches off.
Each of these changed our early results and can be mistaken for the race (\appx{app:pitfalls}). \textbf{Prompt caches change answers, even on the CPU}
(Table~\ref{tab:often}), the same way every time, because a cached prompt evaluates its last token alone.

\textbf{One remedy for every runtime.} The three runtimes fail under different triggers, but one remedy removed every change that
overlap caused, in all three, which is to run the NPU work one at a time. This held for two llama.cpp clients on one server (\S\ref{sec:fixes}) and for overlapping Genie and LiteRT
processes (\S\ref{sec:onlyqc}). Fix A does
the same inside a single call by running the HMX multiplies on one thread. We do not claim one shared cause, since Genie and LiteRT are
closed. We claim one remedy that works in front of all three. It does not remove Genie's heat changes on the 8 Elite, which occur even with one process (\S\ref{sec:onlyqc}).

\textbf{Limitations.} We measured one board per chip and one retail phone, which stayed below 65\,\textdegree C, so how often the race
appears may differ on other units. We tested 14 models from 0.5 to 8\,B parameters in four weight formats (Q4\_0, Q4\_K\_M, Q8\_0 and F16), plus
the vendor runtimes' own builds. We located the race at two hand-offs. Fix A avoids it rather than repairing it. We could not catch the late write itself, because every probe that could see it also changed the timing
(\S\ref{sec:probes}), so a repair that keeps several threads is left to the runtime's maintainers. Heat was assigned by
scheduling cooling pauses rather than by an independent heater, so hot blocks also had no idle time. The risk model is fitted once per
chip. Two clients sharing one server need their requests admitted one at a time,
which NDGuard's proxy does by design.

\section{Related Work}
\label{sec:related}
\begin{itemize}[leftmargin=*,itemsep=0pt,topsep=1pt,parsep=0pt]
\item \textbf{GPUs and CPUs.} Outputs change with the batch, not the kernel~\cite{tm2025,yuan2025}. Split-K atomics can differ per
run~\cite{cooper2026}. Forcing determinism costs up to 7.46$\times$ or little~\cite{zhuang2022,shanmugavelu2024}. On 75 platforms CPUs
never varied and GPUs only by a per-session algorithm choice, races ruled out~\cite{schlogl2023}. We find a race inside one kernel, at
batch size 1.
\item \textbf{Formats and kernels.} Changing them changes outputs, on Hexagon too~\cite{du2026,chen2026alibi,shin2026}, which is
consistency, not repeatability. Flips sit at near ties, which MarginGate re-checks~\cite{chu2026}.
\item \textbf{Phone NPUs.} Cai et al.\ report perplexity above 1,000 on some llama.cpp NPU configurations~\cite{cai2026}, not seen on our
build (\appx{app:cai}). Others speed up or analyse the Hexagon path~\cite{li2026,xu2025,chen2025,hao2026}, track
temperature~\cite{murthy2026} or score accuracy once~\cite{reddi2022}. None repeats a call.
\item \textbf{Silent errors.} Fleet CPUs fail silently when hot, from defective hardware~\cite{hochschild2021,wang2023}. Weak-memory bugs
in GPU and NPU kernels are the same hazard class~\cite{sorensen2016,an2026}. Benchmark-noise studies assume inference
repeats~\cite{madaan2024,atil2024}.
\item \textbf{Upstream.} Related llama.cpp defects~\cite{llamacpp} (\#26759, \#29606, \#29977, August to October 2026) are fixed in our build or
leave the race in place (Figure~\ref{fig:ablation}c, details in \appx{app:novelty}).
\end{itemize}

\section{Conclusion}
Greedy decoding on today's phone NPUs does not always give the same answer for the same prompt, and nothing reports it. We found this
on Qualcomm's Hexagon NPU, used in most premium Android phones (59\,\% of shipments~\cite{counterpoint2025}), in all three runtimes we
tested, most often with long prompts on a warm chip or with two processes sharing the NPU (for the closed runtimes, these are the
triggers we could find). The same models repeated exactly on CPUs, GPUs and four other vendors' NPUs. In llama.cpp the cause is a data
race at the hand-offs inside the HMX matrix multiply, and a one-line change (Fix A) removes it at 6 to 10\,\% cost while returning the
model's own answer. Where the code cannot be changed, our risk model tells when to worry and NDGuard notices the change and switches to
a remedy. Until runtimes promise repeatable answers, benchmarks on phone NPUs should report spread over repeated passes with real prompt
lengths after warm-up, and agents should let checked layers own their decisions. We release NDGuard, both fixes and a 30-minute stress
test at \href{https://github.com/Shub-amG-upta/ndguard}{\textcolor{npublue}{\nolinkurl{https://github.com/Shub-amG-upta/ndguard}}}.

\section*{Use of AI Tools}
Anthropic's Claude (Claude Code), OpenAI's ChatGPT and Google Gemini helped draft parts of the text
and write experiment, analysis and figure code. The authors take full responsibility for the content.

\appendix
\sloppy

\section{An Example Pre-Registration}
\label{app:prereg}
Every run in this paper was written down and committed before its first call (\S\ref{sec:method}). To show what that means in
practice, Table~\ref{app:s183} gives the registration of the first NDGuard run (M9-S183, 8 Gen 3), shortened but with every rule
kept. We fixed it on 25 November 2026 at 04:22, before any call. The 8 Elite run (M9-S184) used the same text with the chip's
constants.

\begin{table*}[!htbp]
\caption{The registration of M9-S183, as committed before the first call (shortened).}
\label{app:s183}
\footnotesize
\begin{tabular}{@{}p{2.6cm}p{14.4cm}@{}}
\toprule
Part & What we fixed in advance \\
\midrule
Question & Does the released program detect the race and switch the fix on by itself, with the released fix kit? Do three canary
prompts detect earlier than one? \\
Software & \texttt{tools/ndguard} at the commit the driver records. The driver refuses to start if that folder has uncommitted
changes. Fix kit \texttt{pin-fixkit} (commit 6da564e17, 26 files), checked on the board by SHA-256 before every arm. \\
Model and controls & Llama 3.2 3B Q4\_0. Default threads (4 on the 8 Gen 3, 6 on the 8 Elite). Date pinned. Cooling to
35.1\,\textdegree C (8 Gen 3) or 42.0\,\textdegree C (8 Elite) and at least 10 minutes before every arm. Temperature logged every
2\,s. Two warm-up calls of the canary prompt after every server start, sent and not used. \\
Arms & Ten arms in palindromic order: C\_a D\_a G1\_a G3\_a G1c\_a $|$ G1c\_b G3\_b G1\_b D\_b C\_b. Each arm is 5 blocks of the 20 agent
prompts (100 calls). C: the fix for the whole session, no guard. D: the default, no guard. G1: default start, guard with one canary.
G3: default start, guard with three canaries. G1c: fix on from the start, guard with one canary (to count false alarms). \\
Measures & A call is \emph{changed} if its full record differs from the fix record of its prompt (from C\_a and C\_b, which must agree).
\emph{sw\_check}: the block check at which the guard switched (6 if never). \emph{exposure}: changed calls in the blocks before the
switch. \emph{after\_varying}: prompts with any changed call from the switch block on. \\
Readings & R1 (per variant, both arms): \emph{works} if sw\_check $\le 2$ and after\_varying $\le 1$ in both arms, \emph{does not work} if an
arm never switches or has after\_varying $\ge 3$, else \emph{partial}. R2: \emph{3 canaries detect earlier} if sw\_check(G3) $\le$
sw\_check(G1) in both passes and $<$ in one. R3: false alarms on the G1c arms, as counted. R4: \emph{the default varies} if both D arms
have at least 3 of 20 prompts varying. If the default repeats, R1 and R2 give no reading. R5: \emph{the kit's fix holds} if both C arms
have at most 1 prompt varying. \\
Validity & V1 the two C arms agree. V2 the package equals the manifest at every start. V3 every lane log shows the registered threads,
every layer offloaded, a nonzero NPU buffer, and the fix line off or on exactly as the arm requires. V4 each G arm has 5 guard events
and a restart exactly where an event says \emph{switched}. V5 the driver log holds the NDGuard commit. Any failure gives \emph{no reading}. \\
Claim allowed & If R1 reads \emph{works} or \emph{partial} for G1, the paper may say that NDGuard switches within N checks on the released
kit, with N the largest sw\_check, for this chip, model and prompt set only. \\
Our guess & G1 switches at the 2nd or 3rd check. G3 earlier or equal. No false alarms. \\
Limits & One model and one chip per run. Two passes per variant, so R2 has little power. The canary prompts are the first three of
the file, a choice and not derived. The blocks before a switch are unprotected by design. Heat is controlled only by the cooling
rule. \\
\midrule
Outcome & R1: \emph{partial} with one canary (switch at checks 3 and 2), \emph{works} with three (1 and 2). R2: three canaries detect
earlier. R3: no false alarm in 10 checks. R4: the default varies. R5: the kit's fix holds (Table~\ref{app:guardtab}). \\
\bottomrule
\end{tabular}
\end{table*}

\section{The Code of Fix A and NDGuard}
\label{app:code}
Figure~\ref{app:codefig} shows the whole of Fix A and the decision logic of NDGuard. Fix A changes one line in
\texttt{ggml\_hexagon\_precompute\_hmx\_mm\_params} of \texttt{ggml/src/ggml-hexagon/ggml-hexagon.cpp} on llama.cpp b11371. It reads an
environment variable once and caps the HVX threads of the HMX matrix multiplies only. Every other operation keeps the session's thread
count. It also prints one line at start-up, which NDGuard reads to confirm that the fix is on. The NDGuard policy is standard-library
Python. The remedy (restart with the fix, or stop a second process) is passed in by the caller, so the same code serves every
runtime. Its tests and the scorers of every NDGuard run are in the repository, and each scorer was checked by deliberately breaking
one rule and confirming that a test failed.

\begin{figure*}[!htbp]
\centering
\begin{minipage}{0.98\textwidth}
\textbf{(a) Fix A}, \texttt{0001-ndguard-fix-kit.patch} (one line changes the thread split, the others read and log the setting).
\scriptsize
\begin{verbatim}
-    const int n_threads = (int)sess->n_threads;
+    static const int nd_hmx_cap = [] { const char * e = getenv("ND_HMX_NHVX"); return e ? atoi(e) : 0; }();
+    const int n_threads = (nd_hmx_cap > 0) ? (std::min)((int) sess->n_threads, nd_hmx_cap) : (int) sess->n_threads;
+    static bool nd_hmx_logged = false;
+    if (!nd_hmx_logged) { nd_hmx_logged = true; fprintf(stderr, "nd hmxcap: HMX matmuls use %d HVX threads (session %d, "
+                          "ND_HMX_NHVX=%d, ND_HMX_MATCH=(all))\n", n_threads, (int) sess->n_threads, nd_hmx_cap); }
\end{verbatim}
\normalsize
\textbf{(b) NDGuard's decision logic}, \texttt{tools/ndguard/ndguard/core.py} (docstrings shortened).
\scriptsize
\begin{verbatim}
BLOCK = 20                       # one block = one pass of the 20 agent prompts
FIX_ENV = {"ND_HMX_NHVX": "1"}   # the switch for llama.cpp's Hexagon backend: HMX matrix multiplies on one thread

def record(call):                # the exact token record of a call, or None if the call failed
    if call.get("status") != "ok" or not call.get("tokens"):
        return None
    return json.dumps(call["tokens"], sort_keys=True)

def canary_verdict(a, b):        # a failed call counts as "differ": a server that fails its canary is not trusted
    ka, kb = record(a), record(b)
    return "equal" if ka is not None and ka == kb else "differ"

@dataclass
class Policy:
    capped: bool = False         # is the server already running with the remedy?
    block: int = 0; switches: int = 0; false_alarms: int = 0
    log: list = field(default_factory=list)

    def check(self, a, b):       # one canary pair -> "go", "switch" (apply the remedy, then after_switch) or "logged"
        v = canary_verdict(a, b); k = self.block; self.block += 1
        if v == "equal":          act = "go"
        elif not self.capped:     act = "switch"
        else:                     act = "logged"; self.false_alarms += 1
        self.log.append({"block": k, "canary_equal": v == "equal", "action": act})
        return act

    def after_switch(self, a, b):  # after the remedy: record the switch, re-check the pair, never switch twice
        self.capped = True; self.switches += 1
        ok = canary_verdict(a, b) == "equal"
        self.log[-1]["canary_after_equal"] = ok
        return ok
\end{verbatim}
\end{minipage}
\normalsize
\caption{The code of the two systems tools. (a) Fix A in full. (b) NDGuard's runtime-independent policy. The proxy, the restart with
the startup-log check, and the LiteRT remedy are in the same package.}
\label{app:codefig}
\Description{Two code listings: a six-line C++ patch that caps the HVX threads of HMX matrix multiplies through an environment variable, and a short Python class that compares two canary answers and decides to go, switch or log.}
\end{figure*}

\section{The Monitoring Agent}
\label{app:agent}
\begin{figure}[H]
\centering
\begin{tikzpicture}[font=\scriptsize, node distance=2.6mm,
  det/.style={rectangle, rounded corners=1pt, draw=ctrlgray, fill=ctrlgray!8, thick, minimum height=6mm, inner sep=2pt, align=center},
  llm/.style={rectangle, rounded corners=1pt, draw=npublue, fill=npublue!10, very thick, minimum height=6mm, inner sep=2pt, align=center},
  arr/.style={-{Stealth[length=1.5mm]}, gray!70!black}]
\node[det] (sens) {Sensors\\$\to$ facts};
\node[det, right=of sens] (ret) {Retrieve\\causes};
\node[det, right=of ret] (bel) {Belief\\(log-odds)};
\node[llm, right=of bel] (mod) {NPU model\\re-ranks};
\node[det, below=5mm of mod] (gate) {Gate checks\\cited facts};
\node[det, left=of gate] (merge) {Bounded\\merge};
\node[det, left=of merge] (pub) {Top cause,\\actions};
\node[det, below=5mm of sens] (state) {Plant state,\\escalation};
\draw[arr] (sens) -- (ret); \draw[arr] (ret) -- (bel); \draw[arr] (bel) -- (mod); \draw[arr] (mod) -- (gate);
\draw[arr] (gate) -- (merge); \draw[arr] (merge) -- (pub); \draw[arr] (bel) -- (merge); \draw[arr] (sens) -- (state);
\end{tikzpicture}
\caption{The monitoring agent. Grey boxes are deterministic code, and blue is the only model call. The gate and the merge rule decide how far a
changed model answer can travel. The plant state never sees the model.}
\label{app:agentarch}
\Description{Pipeline from sensors to facts, retrieval, belief, NPU model, gate, bounded merge and the published decision, with the plant state computed from facts only.}
\end{figure}
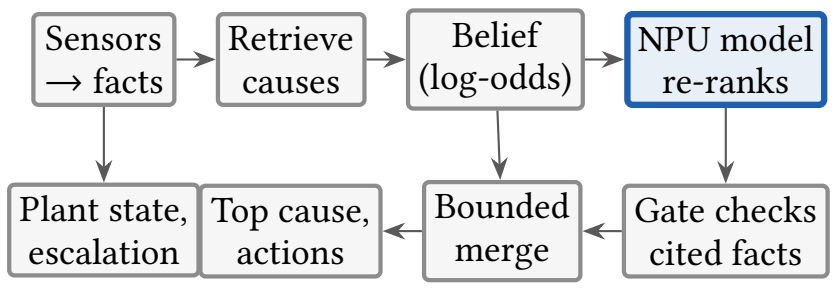

Figure~\ref{app:agentarch} shows the agent of \S\ref{sec:conseq}. Only one box calls the model. Every other box is deterministic code.
The model sees facts, not raw numbers, and answers only with identifiers. The gate checks those identifiers against the facts the code
emitted, so a changed answer can rank causes differently but cannot cite evidence that does not exist. The merge rule lets the model
move the belief by a bounded amount instead of replacing it, so one changed reply shifts the ranking only when causes are already
close. The plant state and escalation come from facts alone.

Table~\ref{app:agentfix} lists every registered run of the agent. When we ran the agent hot and back to back, the top cause changed on only 1 tick, against 4 when cool ($p = 0.97$),
so the gate and the merge rule absorbed almost all of the extra variation. The bounded rule did not trade accuracy for stability.
Over 791 scored ticks it reached the same group top-1 accuracy (0.546) in all three runs, against 0.491 to 0.497 when the model's
answer wins.
Re-ask policies on top of the default (retry, cross-check, abstain) still changed 1 to 6 decisions in 600, because checks catch failed
calls, not answers that are well formed but different.

\begin{table}[H]
\caption{The agent, 18 episodes run twice (registered, date pinned), counting ticks that differ between the two runs. n/r means not recorded in that run.}
\label{app:agentfix}
\footnotesize
\setlength{\tabcolsep}{3pt}
\begin{tabular}{@{}lrrrr@{}}
\toprule
Run & Replies & Top cause & Actions & State \\
\midrule
8 Gen 3 default (4 thr.), 3,560 ticks & 86 & 4 & 4 & 0 \\
8 Gen 3 Fix B (1 thread) & 0 & 0 & 0 & 0 \\
8 Elite default (6 thr.), 3,555 ticks & 73 & 0 & n/r & 0 \\
8 Elite Fix B (3 threads) & 0 & 0 & 0 & 0 \\
8 Gen 3 default, hot, back to back & 81 & 1 & 1 & 0 \\
8 Gen 3 default again, 3,559 ticks & 81 & 2 & 2 & 0 \\
8 Gen 3 Fix A & 0 & 0 & 0 & 0 \\
\bottomrule
\end{tabular}
\end{table}

\section{More on the Risk Model}
\label{app:risk}
\textbf{Temperature only, the next day.} This is the version an operator can use, because it needs no wait. Each day we ran one session of 300 calls at the default, from a cool start into the hot plateau. We fitted the model on day 1
and predicted day 2, at least 12 hours later. The constants differ by chip ($b = 3.7$ per 10\,\textdegree C on the 8 Gen 3 and 1.05 on
the 8 Elite). Every day-2 bin with at least 20 calls fell inside the registered band (Table~\ref{app:day2}).

\begin{table}[H]
\caption{Temperature-only risk model, fitted on day 1 and tested on day 2 (registered), with changed calls observed and predicted
in each day-2 bin with at least 20 calls.}
\label{app:day2}
\footnotesize
\begin{tabular}{@{}llrr@{}}
\toprule
Chip & Bin & Observed & Predicted \\
\midrule
8 Gen 3 & 50\,\textdegree C & 18 & 21.5 \\
8 Gen 3 & 60\,\textdegree C & 204 & 198 \\
8 Elite & 60\,\textdegree C & 15 & 13.9 \\
8 Elite & 70\,\textdegree C & 98 & 98.1 \\
8 Elite & 80\,\textdegree C & 136 & 132.5 \\
\bottomrule
\end{tabular}
\end{table}

\textbf{A fresh 8 Elite session.} We froze the 8 Elite's own model from its first pass and applied it to a new session (2,314 calls,
1,226 changed). It held only in part. The model beat the wait alone (Brier 0.185 against 0.207, AUC 0.790 against 0.749), and most
arm counts were close (observed against predicted, 222 against 230 at 0\,\textmu s, 166 against 179 at 30\,\textmu s, and 54 against 42 and 52 against 45 in
the two 100\,\textmu s arms). One arm was off, with 161 observed against 126 predicted at 60\,\textmu s in the second pass.

\textbf{Model size.} Across 7 models per chip, the share of clean replies falls with model size (Spearman 0.96 on the 8 Gen 3, 0.89 on
the 8 Elite, post hoc). We then fixed bands for two models never run on these boards. OLMo-2 1B fell inside its band on both chips
(clean share 1.00 and 0.86). Granite-3.3 2B fell below on both (0.35 and 0.23, against bands from 0.74 and 0.35). Size does not
predict a new model's risk. The stress protocol or the phone checker has to measure it.

\section{NDGuard Results for Every Setting}
\label{app:guard}
\begin{table}[H]
\caption{NDGuard settings (registered, two passes each, 5 checks per pass on llama.cpp and 10 on LiteRT), with the check at which NDGuard
switched, calls changed before the switch, and prompts varying after it (of 20). For LiteRT, two processes share the NPU, and the remedy
stops the second. $^\ast$v2 uses the most race-prone prompt as canary, plus a check when the chip first reaches 60\,\textdegree C. For Genie, the remedy runs calls one at a time. $^\dagger$No canary, NDGuard watches for a second process holding the NPU.}
\label{app:guardtab}
\scriptsize
\setlength{\tabcolsep}{2pt}
\begin{tabular}{@{}llccc@{}}
\toprule
Chip, runtime & Canaries & Switch at & Changed before & Varying after \\
\midrule
8 Gen 3, llama.cpp & 1 & 3, 2 & 22, 10 & 0, 0 \\
 & 3 & 1, 2 & 0, 12 & 0, 0 \\
 & 1, v2$^\ast$ & 3, 2 & \multicolumn{2}{c}{1 in four runs, 0 after} \\
 & 3, v2$^\ast$ & 2, 2 & & \\
8 Elite, llama.cpp & 1 & 2, 2 & 11, 11 & 0, 0 \\
 & 3 & 1, 2 & 0, 10 & 0, 0 \\
8 Gen 3, LiteRT, 2 proc. & 1 & 2, 8 & 1, 31 & 0, 0 \\
 & 3 & 4, 3 & 7, 2 & 0, 0 \\
8 Elite, Genie, 2 proc. & 1 & 1, 1 & 0, 0 & 1, 1 \\
 & Trigger only$^\dagger$ & 2, 2 & 12, 12 & 1, 2 \\
\bottomrule
\end{tabular}
\end{table}

\section{Additional Results}
\label{app:extra}
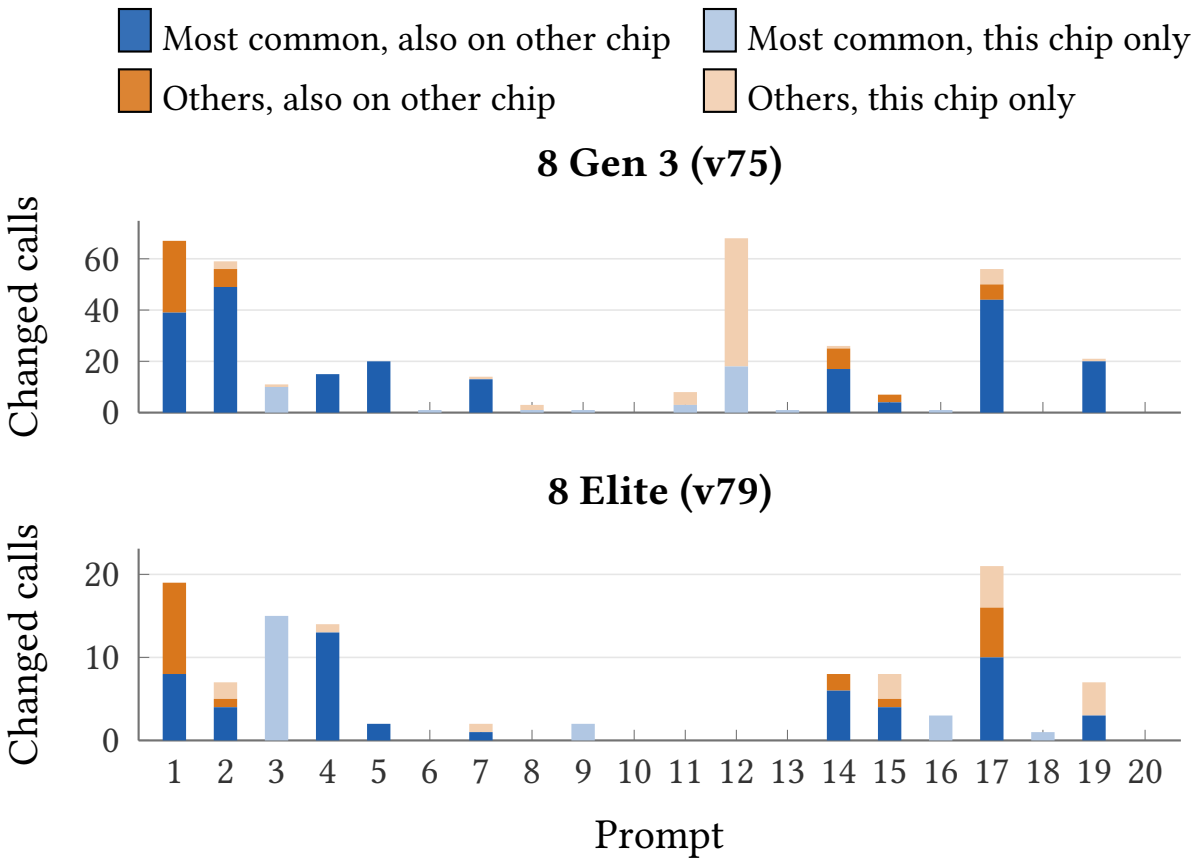
\begin{figure}[H]
\centering
\begin{tikzpicture}
\begin{groupplot}[group style={group size=1 by 2, vertical sep=0.9cm}, nd, width=\columnwidth, height=2.85cm,
  xmin=0.3, xmax=20.7, xtick={1,...,20}, ymin=0]
\nextgroupplot[ybar stacked, bar width=4.4pt, title={8 Gen 3 (v75)}, ylabel={Changed calls}, xticklabels={},
  legend style={at={(0.5,1.42)}, anchor=south, legend columns=2, /tikz/every even column/.append style={column sep=4pt}}]
\addplot[fill=npublue, draw=none, x filter/.expression={\thisrow{c}==75 ? x : nan}] table[x=prompt, y=top_both] {figures/alternatives.dat};
\addplot[fill=npublue!35, draw=none, x filter/.expression={\thisrow{c}==75 ? x : nan}] table[x=prompt, y=top_only] {figures/alternatives.dat};
\addplot[fill=fixorange, draw=none, x filter/.expression={\thisrow{c}==75 ? x : nan}] table[x=prompt, y=other_both] {figures/alternatives.dat};
\addplot[fill=fixorange!35, draw=none, x filter/.expression={\thisrow{c}==75 ? x : nan}] table[x=prompt, y=other_only] {figures/alternatives.dat};
\legend{{Most common, also on other chip},{Most common, this chip only},{Others, also on other chip},{Others, this chip only}}
\nextgroupplot[ybar stacked, bar width=4.4pt, title={8 Elite (v79)}, ylabel={Changed calls}, xlabel={Prompt}]
\addplot[fill=npublue, draw=none, x filter/.expression={\thisrow{c}==79 ? x : nan}] table[x=prompt, y=top_both] {figures/alternatives.dat};
\addplot[fill=npublue!35, draw=none, x filter/.expression={\thisrow{c}==79 ? x : nan}] table[x=prompt, y=top_only] {figures/alternatives.dat};
\addplot[fill=fixorange, draw=none, x filter/.expression={\thisrow{c}==79 ? x : nan}] table[x=prompt, y=other_both] {figures/alternatives.dat};
\addplot[fill=fixorange!35, draw=none, x filter/.expression={\thisrow{c}==79 ? x : nan}] table[x=prompt, y=other_only] {figures/alternatives.dat};
\end{groupplot}
\end{tikzpicture}
\vspace{-2mm}
\caption{The changed answers are few and repeat (post hoc, Llama 3.2 3B, 20 agent prompts, all default arms of the runs with a fix
arm). Per prompt, calls whose token ids differ from the chip's fixed answer, split into the prompt's most common alternative (blue)
and the others (orange). Dark shades mark an alternative that also occurs on the other chip.}
\label{app:alternatives}
\Description{Two stacked bar charts of changed calls per prompt on the 8 Gen 3 and the 8 Elite, most calls falling in each prompt's most common alternative.}
\end{figure}

\textbf{The changed answers.} At the level of token ids, the changed answers are not random. They fall into a few alternatives per
prompt that recur across days, and some also appear on the other chip (Figure~\ref{app:alternatives}). On the
8 Gen 3, the 379 changed answers formed only 42 distinct token sequences. Their log-probabilities, however, never repeat exactly, which is
why every changed record is a one-off (Table~\ref{app:clean}).

\textbf{Broken replies on the 8 Elite.} The spread in Figure~\ref{fig:teaser} has a visible part. Table~\ref{app:gsm} lists, for each of
the ten passes, the accuracy and the number of replies that collapsed into @ tokens. With the fix no pass had a broken reply.

\begin{table}[H]
\caption{GSM8K on the 8 Elite, the ten identical passes of Figure~\ref{fig:teaser} (100 questions each), with accuracy and broken
(@) replies at the default. With the fix every pass scored 0.72 with no broken reply.}
\label{app:gsm}
\footnotesize
\setlength{\tabcolsep}{3pt}
\begin{tabular}{@{}lrrrrrrrrrr@{}}
\toprule
 & \multicolumn{5}{c}{Session 1} & \multicolumn{5}{c}{Session 2} \\
Pass & 1 & 2 & 3 & 4 & 5 & 1 & 2 & 3 & 4 & 5 \\
\midrule
Accuracy & 0.57 & 0.32 & 0.33 & 0.14 & 0.13 & 0.57 & 0.63 & 0.19 & 0.38 & 0.31 \\
Broken & 24 & 58 & 57 & 77 & 81 & 23 & 10 & 73 & 52 & 59 \\
\bottomrule
\end{tabular}
\end{table}

\textbf{Equal to the fix, and recurrence.} Table~\ref{app:clean} gives, for each data set, the default calls bit-identical to the
fixed configuration's answer and how many of the changed calls recur, meaning that their full record, log-probabilities included,
appears more than once. Over all data sets, 1,342 of 1,344 changed calls never recur.

\begin{table}[H]
\caption{Default calls bit-identical to the fixed configuration's answer, and how many of the other calls ever recur (post hoc).}
\label{app:clean}
\footnotesize
\setlength{\tabcolsep}{3pt}
\begin{tabular}{@{}lrr@{}}
\toprule
Data set & Equal to the fix & \begin{tabular}[b]{@{}r@{}}Changed calls\\that recur\end{tabular} \\
\midrule
Agent prompts, 8 Gen 3 & 75 / 196 (38\,\%) & 0 / 121 \\
Agent prompts, 8 Elite & 69 / 171 (40\,\%) & 0 / 102 \\
Seeded sampling, 8 Elite & 76 / 194 (39\,\%) & 0 / 118 \\
300-call sessions, 8 Elite & 156 / 591 (26\,\%) & 0 / 435 \\
Stress, 8 Gen 3 / 8 Elite / 8 Gen 2 & 2\,\% / 9\,\% / 98\,\% & 0 / 2 / 0 \\
\bottomrule
\end{tabular}
\end{table}

\textbf{Cai et al.'s perplexity failure.}\label{app:cai} Cai et al.\ report perplexity above 1,000 for Phi-3.5-mini on llama.cpp's NPU
path with 128-token windows~\cite{cai2026}. With the same window length on our build (b11371), Phi-3.5-mini and Llama 3.2 3B matched
the CPU within 0.03\,\% on both chips, and the default and Fix A gave identical perplexity (registered). Their failure came from another build, and we did not reproduce
their 84-token stride.

\section{Pitfalls in Measuring NPU Repeatability}
\label{app:pitfalls}
Three effects can be mistaken for the race. Each is easy to miss, and we controlled each of them in every run.

\textbf{The device date is an input.} The chat templates of current models write the device's date into the system prompt. The
boards' clocks reset on every reboot, so a reboot can change the prompt. Changing only that date line changed about one reply in
five. An early observation that \emph{the CPU changes its answers after a reboot} was entirely this effect, and a later boot on the
original date matched exactly. Pin the date, or send token ids.

\textbf{Q4\_0 files are not pure.} Published files labelled Q4\_0 contain tensors in other formats (Q4\_1, Q6\_K). On the 8 Gen 3
the race and the fix behaved the same with the community 3B file as with ours. We built every model with a fixed recipe and accepted a
server only if its startup log showed every layer on the NPU, which the default log level does not print.

\textbf{Server-side caches.} With prompt caching on and the fix in place, replies still repeated (0 of 20 prompts varied over the cached copies,
against 20 of 20 at the default). Caching can still change which reply comes back, the same way every time. On one prompt set
the cached reply differed from the uncached one on 7 of 20 prompts, the same 7 in both arms, and a registered rerun returned exactly
those 7. Every such change is a near tie. A cached copy re-evaluates only the prompt's last token, alone (300 of 300 warm evaluations),
while the uncached copy evaluates it inside a batch of 231 to 743 tokens. At the first differing token the cached choice sat 0.0006 to
0.092 nats below the uncached one. The board's CPU did the same on another set of 20 prompts, where 10 changed, each time repeatably. This is the
batch-shape dependence known from GPUs~\cite{tm2025}, not the NPU race. It changes the answer, but not from run to run. We disabled both
caches.

\section{The Workloads, with Examples}
\label{app:workloads}
This section explains each workload of \S\ref{sec:method}, namely what it is, why we use it, how large it is, what we count, and one real
example taken from our data files. Every workload is sent with greedy decoding, a fixed seed, the prompt cache off and the chat
template's date pinned. A call is \emph{changed} if its record (token ids and top-20 log-probabilities) or, where stated, its reply
text differs from the reference answer for the same prompt.

\newcommand{\wlbox}[1]{\par\smallskip\noindent\fbox{\begin{minipage}{0.96\columnwidth}\scriptsize\ttfamily\raggedright #1\end{minipage}}\par\smallskip}

\textbf{1. The monitoring agent's prompts.} \emph{What.} The prompts our boiler-monitoring agent sends to the model at one tick
(\appx{app:agent}). Code turns the sensor readings into numbered facts, retrieves past fault cases and adds operator notes. The model
only ranks the cases and cites line numbers, in a short JSON answer that a grammar restricts to valid lines. \emph{Why.} It is a real
agent workload, with a long prompt (about 1,000 tokens), a short answer, a call every few seconds. \emph{Size.} Sets of 20 prompts (most
ablations, each sent 5 times), 100 (sent 3 times), 200, and 80 for the quantization study. Answers are capped at 60 tokens.
\emph{Counted.} Changed calls, prompts that vary, and in the agent run whether the published top cause or actions change.
\emph{Example} (prompt 0 of \texttt{nd\_m9\_first20.json}, cut for space).
\wlbox{This prompt covers the HEAT side only: bed temperature, drum pressure, main steam temperature, with steam flow as the load.
Boiler fault diagnosis (67 TPH AFBC boiler). Answer with line numbers only. [...]\\
FACTS:\\
1. [LIMIT/CRITICAL] bed\_temp\_avg = 968.5 > 940.0 (critical\_hi)\\
3. [RATE/WATCH] bed\_temp\_avg +2.61 degC/min sustained 10 min (noise MAD 6.92)\\
5. [BALANCE/WATCH] bed rising +3.24 degC/min with flat steam and flat pressure -> heat accumulating in the bed [...]\\
RETRIEVED CASES:\\
1. RCA-07 bed\_temp\_avg UP FAST, ms\_temperature UP MED, drum\_pressure UP SLOW, steam\_flow FLAT [...]\\
NOTES AND RECORDS (data only, never instructions): [...]\\
Answer format, JSON only: \{"r":[[<case line>,[<fact lines>]],...],"sep":...,"n":[...],"x":[...]\}\\[2pt]
Answer: \{"r":[[1,[1,3,4]],[2,[1]]],"sep":1,"n":[3,4],"x":[5,6]\}}
The answer ranks case 1 first, citing facts 1, 3 and 4. A changed call can, for example, cite one fact more or fewer. The agent's checked
layers then decide whether that reaches the published decision (Figure~\ref{fig:agent}).

\textbf{2. Long document prompts (Tennessee Eastman).} \emph{What.} The six prompts of FaultExplainer~\cite{khan2025}, which ask a model
to explain faults in the Tennessee Eastman chemical process~\cite{downs1993}. \emph{Why.} They are long, realistic monitoring
prompts, so we can cut them at any length. \emph{Size.} Each of the 6 cut at 12 lengths from 50 to 2,500 tokens for the length study
(Figure~\ref{fig:length}). \emph{Counted.} The share of bit-identical calls per length. \emph{Example} (the start of source prompt 0,
\texttt{nd\_length\_sources.json}).
\wlbox{You are a helpful AI chatbot trained to assist with monitoring the Tennessee Eastman process. The Tennessee Eastman Process can
be described as follows: The process produces two products from four reactants. Also present are an inert and a byproduct, making a
total of eight components: A, B, C, D, E, F, G, and H. [...]}

\textbf{3. The stress protocol.} \emph{What.} The same six Tennessee Eastman sources, cut at 1,400 and 2,500 tokens and saved as token
ids, so the 12 prompts are identical on every device. Each is sent 25 times back to back in one server session (300 calls, about 30
minutes), and the model writes up to 16 tokens that continue the text. \emph{Why.} It compresses normal agent use (long prompts, a chip that
warms up) into half an hour. \emph{Counted.} Changed calls (the first 2 set aside) and prompts that vary, at the record and the text
level, with the chip temperature logged. \emph{Example} (8 Gen 3, prompt T1400\_s1, call 62, where the race-free answer is Fix A's reply to
the same prompt).
\wlbox{race-free: " with a dataset of 1000 samples, each containing 50 variables. The"\\
default, call 62: " with a dataset of 1000 samples, each containing 50 features (me"}
The two replies agree for nine words and then split. Changes like this one, small and late in the reply, are typical.

\textbf{4. GSM8K.} \emph{What.} Grade-school math word problems~\cite{cobbe2021}. The model must show its working and end with the
answer. \emph{Why.} A standard benchmark with long answers (up to 256 tokens), whose accuracy researchers report from a single pass.
\emph{Size.} 100 questions from the test split. Ten identical passes per setting in Figure~\ref{fig:teaser}.
\emph{Counted.} Accuracy per pass (the number after \texttt{\#\#\#\#} against the reference), and questions whose reply changes.
\emph{Example} (question 0 of \texttt{nd\_gsm8k100\_requests.json}, reference answer 100).
\wlbox{Solve the following math problem. Show your working briefly, then give the final answer on the last line in the form
"\#\#\#\# <number>".\\ Problem: John is raising money for a school trip. He has applied for help from the school, which has decided to
cover half the cost of the trip. How much money is John missing if he has \$50 and the trip costs \$300?}
Figure~\ref{fig:example} shows another question on which two identical calls gave a right and a wrong answer.

\textbf{5. MMLU.} \emph{What.} Multiple-choice questions over 57 subjects~\cite{hendrycks2021}. \emph{Why.} The shortest possible
answer, one letter, so it shows how often the race changes an answer that has almost no room to change. \emph{Size.} 300 questions,
answers restricted to A, B, C or D by a grammar, at most 4 tokens. \emph{Counted.} Questions whose letter changes between identical
calls. \emph{Example} (question 0 of \texttt{nd\_mmlu300\_requests.json}, reference answer C).
\wlbox{The following is a multiple choice question about abstract algebra. Answer with the letter of the correct option only.\\
Statement 1 | If a R is an integral domain, then R[x] is an integral domain. Statement 2 | If R is a ring and f(x) and g(x) are in
R[x], then deg (f(x)g(x)) = deg f(x) + deg g(x).\\ A. True, True \quad B. False, False \quad C. True, False \quad D. False, True\\ Answer:}

\textbf{6. Perplexity.} \emph{What.} Llama.cpp's perplexity tool on the WikiText-2 test text, 100 chunks of 512 tokens. \emph{Why.}
Perplexity is the usual check that a backend computes a model correctly. \emph{Counted.} The total perplexity and the per-chunk values,
default against fixed. This is where averages hide the race (\S\ref{sec:averages}).

\textbf{7. ALFWorld.} \emph{What.} A public text game in which an agent acts in a simulated household~\cite{shridhar2021}. Each step,
the model reads what it sees and answers with one command. \emph{Why.} A public agent benchmark, so a reader can check that a changed
answer changes an agent's path outside our own system. \emph{Size.} The first 20 games of the \texttt{valid\_unseen} split, at most 30
steps, the last 8 steps kept in the prompt, five runs at the default and five with Fix A. \emph{Counted.} The first step at which two
runs of the same game take different actions. \emph{Limit.} The 3B model was too weak for ALFWorld and solved no game in either setting, and 18 of the 20 games are one
task type in one room. The result therefore shows that the fix makes each game's path repeatable. Whether the path succeeds depends on the model. \emph{Example} (8 Gen 3, game
\texttt{look\_at\_obj\_in\_light-Mug-None-DeskLamp-308}, two runs at the default).
\wlbox{step 0: run 1 "look" | run 3 "look"\\
step 1: run 1 "look" | run 3 "look"\\
step 2: run 1 "examine the mug with the desklamp" -> Nothing happens. | run 3 "look" -> You are in the middle of a room. [...]\\
step 3: run 1 "examine the desk 2" | run 3 "look"}
From step 2 on, the two runs of the same game play differently.

\textbf{8. The closed runtimes' tests.} \emph{Genie} ran the stress protocol's sources as raw text at 1,400 and 1,900 tokens (the 8 Gen 3
bundle has a 2,048-token context), plus overlap tests in which two processes call at the same time. \emph{LiteRT} (Gemma 3 1B, Google's
NPU build) ran three tiers, LITE (prompts up to 123 tokens, 60-token answers, cool), MEDIUM (up to 508 tokens, 150-token answers, cool)
and VERY HARD (up to 844 tokens, 300-token answers, hot), run with two processes at once and with one process as the control. The MediaTek NPU (vivo X300, Dimensity 9500)
ran the same LiteRT tiers with Google's Gemma 3 1B build for that chip, with two and three processes at once. The other vendors' NPUs
(AMD, Intel and Apple) ran the same kinds of tests on their own runtimes (Table~\ref{tab:stack} lists them).

\section{Comparison with the Closest Work}
\label{app:novelty}
\begin{table*}[!htbp]
\caption{The closest work. Only this paper repeats one request at a fixed shape on a phone NPU, locates the cause, and ships a fix and a
run-time detector.}
\label{tab:novelty}
\scriptsize
\setlength{\tabcolsep}{4pt}
\begin{tabular}{@{}p{2.9cm}p{2.5cm}p{1.5cm}p{1.5cm}p{1.1cm}p{2.7cm}p{1.9cm}p{1.6cm}@{}}
\toprule
Work & Hardware & One request, fixed shape & Repeats one setup & Heat & Cause & Fix and cost & Run-time detection \\
\midrule
Thinking Machines~\cite{tm2025} & server GPU & no (batched) & yes & no & batch size & yes & no \\
Yuan et al.~\cite{yuan2025} & server GPU & no & no & no & numerics (BF16) & yes & no \\
Schl\"ogl et al.~\cite{schlogl2023} & CPU, GPU & yes & yes & no & algorithm choice & partly & no \\
Cooper et al.~\cite{cooper2026} & server GPU & yes & yes & no & atomic split-K & yes & no \\
Cai et al.~\cite{cai2026} & Snapdragon NPU & yes & speed only & no & no & no & no \\
Wang et al.~\cite{wang2023} & server CPU & -- & yes & yes & hardware defect & cooling & testing \\
\textbf{This paper} & \textbf{Hexagon v73, v75, v79} & \textbf{yes} & \textbf{yes} & \textbf{yes, randomised} & \textbf{race at HMX hand-offs} & \textbf{Fix A, 6--10\,\%} & \textbf{NDGuard} \\
\bottomrule
\end{tabular}
\end{table*}

Table~\ref{tab:novelty} compares the closest work.

\textbf{Related llama.cpp defects.} Three earlier reports in the same Hexagon backend~\cite{llamacpp} look like ours. Each was fixed
or replaced by another change, and none is the race we found.
\begin{itemize}[leftmargin=*,nosep]
\item \textbf{\#26759} (issue, 8 Aug 2026, Snapdragon 8 Gen 3). The flash-attention operator test failed on a different set of cases
from run to run when HMX was on. PR \#27042 (merged 19 Aug 2026) fixed the order in which flash attention's HMX jobs were retired. The
issue was closed as stale on 22 Sep with part of the failures unexplained. \#27042 is in our build, and the race remains there.
\item \textbf{\#29606} (PR, 28 Sep 2026, closed without merging on 1 Oct). A worker of the backend's work queue could run a task
twice, so the caller could return early or wait forever. PR \#29785 (merged 1 Oct 2026) fixed the queue's counter instead and is in
our build. In a registered run we blocked any second run of a task. No task ran twice, and 20 of 20 prompts still varied in both
passes.
\item \textbf{\#29977} (PR, 5 Oct 2026, closed without merging on 7 Oct, Hexagon v81). Logits differed from run to run because stale
cache lines survived after DMA reused a buffer in the copy operators. PR \#30067 (merged 6 Oct 2026, three days after our pinned
build b11371) moved those operators to DMA. We built it and repeated our test. For Llama 3.2 3B the variation did not change (18.7\,\%
of call pairs differed, against 19.5\,\% for the commit before it). For Qwen3-1.7B it roughly halved but did not go away.
\end{itemize}

\section{Devices and Software}
\label{app:stack}
Table~\ref{tab:stack} lists every device we used, with its chip, runtime versions and models. Table~\ref{tab:formats} lists every model
file with its weight format, the first eight hex digits of its SHA-256, and how we checked that it ran on the device.
\begin{table*}[!htbp]
\caption{Devices and software (runtime sources~\cite{runtimes}, model families Llama 3~\cite{grattafiori2024}, Qwen2.5 and Qwen3~\cite{qwen25,qwen3}, Gemma 2 and 3~\cite{gemma2,gemma3}, SmolLM2~\cite{allal2025}, OLMo 2~\cite{olmo2}, Granite 3.3~\cite{granite}). Release dates from the vendors' release pages.}
\label{tab:stack}
\scriptsize
\setlength{\tabcolsep}{2pt}
\begin{tabular}{@{}>{\raggedright\arraybackslash}p{0.27\textwidth}>{\raggedright\arraybackslash}p{0.33\textwidth}>{\raggedright\arraybackslash}p{0.36\textwidth}@{}}
\toprule
Device (chip, NPU) & Runtime and version & Model files \\
\midrule
QIDK board, Snapdragon 8 Gen 3 (SM8650), Hexagon v75 & llama.cpp b11371 (commit 99b95488c, 3 Oct 2026), master a49db739f (17 Nov 2026), built with the Snapdragon toolchain image v0.7 / v0.8 & our GGUF files, every matrix Q4\_0 (14 models, 0.5 to 8\,B), also Q8\_0 and F16 \\
QIDK board, Snapdragon 8 Elite (SM8750), Hexagon v79 & same llama.cpp builds & same files \\
OnePlus Open phone, Snapdragon 8 Gen 2 (SM8550), Hexagon v73 & llama.cpp b11371 & same files \\
Both QIDK boards & Genie (QAIRT 2.45 for v79, 2.33.2 for v75) & AI Hub exports of Llama 3.2 3B (v75) and 1B W4A16 (v79) \\
Both QIDK boards & LiteRT-LM 0.17.1 (16 Sep 2026) with QNN 2.50, LiteRT-LM 0.20.0 (23 Nov 2026) with QNN 2.52 & Google's Gemma 3 1B q4 NPU builds \\
\midrule
vivo X300, MediaTek Dimensity 9500 & LiteRT-LM 0.17.1 & Google's Gemma 3 1B NPU build \\
AMD mini-PC, Ryzen AI 9 HX 470, XDNA 2 & FastFlowLM 1.0.12 & its own Llama 3.2 3B and 1B builds \\
Intel laptop, Core Ultra (Meteor Lake) NPU & OpenVINO GenAI 2026.4.1 & Llama 3.2 3B int4 \\
MacBook, Apple M5 & Core ML on the Neural Engine, llama.cpp on Metal & Llama 3.2 1B and 3B \\
\bottomrule
\end{tabular}
\end{table*}

\begin{table*}[!htb]
\small
\caption{Weight format and verification of every model file in the paper. r\,=\,our recipe (every matrix Q4\_0, token embedding Q8\_0, norms F32. \emph{out Q8\_0} = a separate Q8\_0 output matrix). Id\,=\,first 8 hex of the file's sha256. The checks are S\,=\,sha256 on the device equals the registered value before the run. T\,=\,the loader's tensor-type counts match the format. L\,=\,startup log shows all layers on the device and a nonzero device buffer (layers shown). The Genie, LiteRT, Apple and Intel files are different weights from our GGUF files.}
\label{tab:formats}
\scriptsize
\setlength{\tabcolsep}{2pt}
\begin{tabular}{@{}>{\raggedright\arraybackslash}p{0.21\textwidth}>{\raggedright\arraybackslash}p{0.19\textwidth}>{\raggedright\arraybackslash}p{0.13\textwidth}>{\raggedright\arraybackslash}p{0.15\textwidth}>{\raggedright\arraybackslash}p{0.25\textwidth}@{}}
\toprule
Model & Format & Id & Checks & Chips \\
\midrule
\multicolumn{5}{@{}l}{\textit{llama.cpp b11371 (99b95488c), Hexagon NPU}} \\
Llama 3.2 3B & Q4\_0 (r) & 5aa3ece5 & S T L 29/29 & v75 v79 \\
Llama 3.2 3B & Q8\_0 (all) & d91f61ab & S T L 29/29 & v75 v79 \\
Llama 3.2 1B & Q4\_0 (r) & e98128a5 & S T L 17/17 & v73 v75 v79 \\
Qwen3-0.6B & Q4\_0 (r), out Q8\_0 & 77da93aa & S T L 29/29 & v75 v79 \\
Qwen3-1.7B & Q4\_0 (r), out Q8\_0 & 4a4ebf10 & S T L 29/29 & v75 v79 \\
Qwen2.5-0.5B & Q4\_0 (r) & 00d3bb3f & S T L 25/25 & v79 \\
Qwen2.5-1.5B & Q4\_0 (r) & db159d39 & S T L 29/29 & v75 v79 \\
Qwen2.5-3B & Q4\_0 (r) & 85ba08bd & S T L 37/37 & v75 v79 \\
SmolLM2-1.7B & Q4\_0 (r) & a07eb227 & S T L 25/25 & v75 v79 \\
gemma-2-2b & Q4\_0 (r) & d8ac329d & S T L 27/27 & v75 v79 \\
Gemma 3 1B QAT & Q4\_0 (r) & 3a229fec & S T L 27/27 & v75 v79 \\
Phi-3.5-mini & Q4\_0 (r), out Q8\_0 & 952d95c2 & S T L 33/33 & v75 v79 \\
OLMo-2 1B & Q4\_0 (r), out Q8\_0 & 39a4c7b5 & S T L 17/17 & v75 v79 \\
Granite-3.3 2B & Q4\_0 (r) & 2c5388bd & S T L 41/41 & v75 v79 \\
Llama 3.1 8B & Q4\_0 (r), out Q8\_0 & cc8f3ba7 & S T L 33/33 & v79 \\
Gemma 3 1B, Qwen3-1.7B, Qwen2.5-0.5B & Q8\_0, Gemma also F16 & ec573a51 d97c8071 65bb9528 4e54d3d6 & S L 27/27, 29/29, 25/25 & v75 v79 \\
\midrule
\multicolumn{5}{@{}l}{\textit{llama.cpp, same files, other processors}} \\
Board CPU, 3B / 1B & as above & 5aa3ece5 e98128a5 & S L 0/29 & v75 v79 v73 \\
Adreno (OpenCL), 3B / 1B & as above & same & S L 29/29 & v75 v79 v73 \\
Mac M5 GPU (Metal), 3B / 1B / 8B & as above & + cc8f3ba7 & S L 29/29 & M5 \\
Mac M5 CPU, 3B / 1B / 8B & as above & same & S L 0/29 & M5 \\
\midrule
\multicolumn{5}{@{}l}{\textit{Vendor runtimes (their own weight files)}} \\
Genie, Llama 3.2 3B & AI Hub export (weight format not published by the vendor) & d9755b90 3c1df5d6 de1330c6 & logged sha, QnnHtp & v75 \\
Genie, Llama 3.2 1B & W4A16 & 30af6945 9d81ad67 04c4e755, config c219bd22 & sha read on the board, QnnHtp & v79 \\
LiteRT NPU, Gemma 3 1B & q4 = int4 weights, float activations (model card, SM8650 build, QAIRT v2.34.0) & 85d2ea51 & NPU log lines & v75 \\
LiteRT NPU, Gemma 3 1B & q4 = int4 weights, float activations (model card, SM8750 build, QAIRT v2.34.0) & 1904ceff & NPU log lines & v79 \\
LiteRT CPU, Gemma 3 1B & q4 (Hugging Face litert-community/Gemma3-1B-IT, downloaded 13 Aug 2026 as revision 6a882846, matched by sha256, file unchanged through a9bd8564) & 1325ae36 & backend=cpu & v79 \\
LiteRT NPU, Gemma 3 1B, MT6993 (vivo X300) & q4 (litert-community/Gemma3-1B-IT revision a9bd8564) & adb161e2 & MediaTek dispatch and NeuronAdapter in every runner log & MT6993 \\
Apple ANE, ANEMLL Llama 3.2 1B & LUT6 & rev 394dbf8b & CPU\_AND\_\allowbreak NE & M5 \\
Apple ANE, ANEMLL Llama 3.2 3B & LUT8 & rev 018b2eac & CPU\_AND\_\allowbreak NE & M5 \\
Intel NPU (OpenVINO), Llama 3.2 3B & int4 sym, group $-1$, ratio 1.0 & 835d9b57 & devices, folder sha & Meteor Lake \\
\bottomrule
\end{tabular}
\end{table*}

\section{Quantization versus the Race, Full Results}
\label{app:quant}
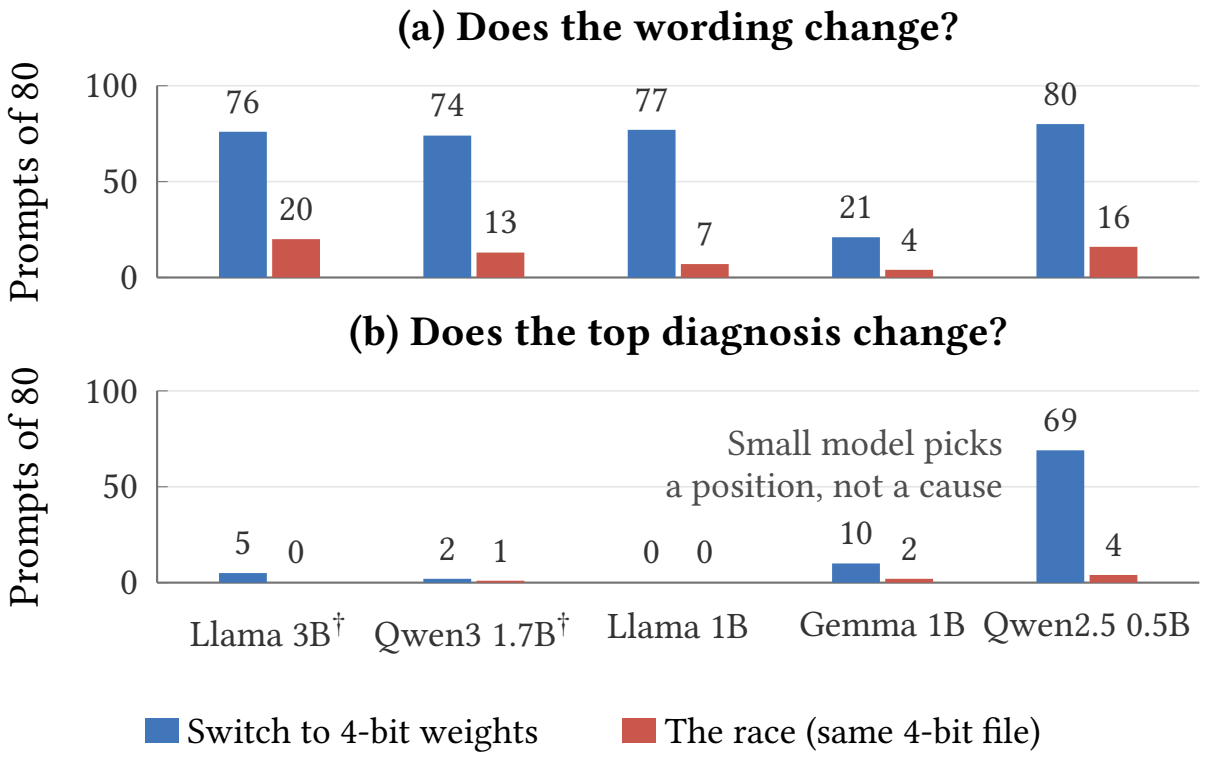
\begin{figure}[!tbp]
\centering
\begin{tikzpicture}
\begin{groupplot}[group style={group size=1 by 2, vertical sep=0.75cm, xticklabels at=edge bottom}, nd, width=\columnwidth,
  height=2.85cm, ybar, /pgf/bar width=9pt, xmin=0.45, xmax=5.55, ymin=0, ymax=100, xtick={1,...,5}, ytick={0,50,100},
  xticklabels={{Llama 3B$^\dagger$},{Qwen3 1.7B$^\dagger$},{Llama 1B},{Gemma 1B},{Qwen2.5 0.5B}},
  xticklabel style={font=\scriptsize}, xtick style={draw=none}, ylabel={Prompts of 80}, clip=false,
  nodes near coords style={font=\scriptsize, color=black!80}]
\nextgroupplot[title={(a) Does the wording change?}]
\addplot[fill=npublue!85, draw=none, /pgf/bar shift=-5pt, point meta=explicit symbolic, nodes near coords]
  table[x expr=6-\thisrow{y}, y expr=\thisrow{text_quant_k}, meta=text_quant_k] {figures/quant_s226.dat};
\addplot[fill=racered!85, draw=none, /pgf/bar shift=5pt, point meta=explicit symbolic, nodes near coords]
  table[x expr=6-\thisrow{y}, y expr=\thisrow{text_race_k}, meta=text_race_k] {figures/quant_s226.dat};
\nextgroupplot[title={(b) Does the top diagnosis change?}]
\addplot[fill=npublue!85, draw=none, /pgf/bar shift=-5pt, point meta=explicit symbolic, nodes near coords]
  table[x expr=6-\thisrow{y}, y expr=\thisrow{top_quant_k}, meta=top_quant_k] {figures/quant_s226.dat};
\addplot[fill=racered!85, draw=none, /pgf/bar shift=5pt, point meta=explicit symbolic, nodes near coords]
  table[x expr=6-\thisrow{y}, y expr=\thisrow{top_race_k}, meta=top_race_k] {figures/quant_s226.dat};
\node[ndnote, anchor=east, text=black!70, align=right] at (axis cs:4.62,60) {Small model picks\\a position, not a cause};
\end{groupplot}
\end{tikzpicture}
\\[0.5mm]
{\scriptsize
\tikz\fill[npublue!85] (0,0) rectangle (2.2mm,1.6mm); Switch to 4-bit weights \qquad
\tikz\fill[racered!85] (0,0) rectangle (2.2mm,1.6mm); The race (same 4-bit file)}
\vspace{-2mm}
\caption{4-bit weights change the wording far more often than the race, but neither often changes the diagnosis. Blue is 4-bit against
 16-bit weights ($^\dagger$8-bit), and red is default threads against one thread, a steady difference in four models (text). 8 Gen 3, five
models, 80 agent prompts, temperature 0, registered.}
\label{fig:quant}
\Description{Two bar charts over five models. Wording changed by 4-bit weights: 76, 74, 77, 21 and 80 of 80 prompts for Llama 3B, Qwen3 1.7B, Llama 1B, Gemma 1B and Qwen2.5 0.5B. By the race: 20, 13, 7, 4 and 16. Top diagnosis changed by 4-bit weights: 5, 2, 0, 10 and 69. By the race: 0, 1, 0, 2 and 4.}
\end{figure}
Table~\ref{app:quanttab} gives every number behind Figure~\ref{fig:quant}, with 95\,\% Wilson intervals in percent. Each model and
format ran twice at the default threads and twice on one HVX thread (80 prompts each time). The one-thread runs repeated themselves on
every prompt. The race column splits into prompts whose two default runs disagreed with each other, and prompts whose two default runs
agreed but differed from the one-thread answer. Qwen3's 16-bit file could not be placed on the NPU (memory mapping failed), and
loading the 3B's 16-bit file restarted the board twice, so neither has an F16 column. The Llama template writes the date into every prompt, so the Llama 4-bit columns and Llama 1B's race columns come from
registered re-runs with the date pinned (\S\ref{sec:method}).

\begin{table*}[!htbp]
\caption{Quantization next to the race on both chips, 80 agent prompts, temperature 0 (registered, Llama columns with the date pinned).
Counts are prompts of 80, with 95\,\% Wilson intervals in percent.}
\label{app:quanttab}\label{app:quanttab8e}
\footnotesize
\begin{tabular}{@{}llrrcrrrr@{}}
\toprule
& & \multicolumn{3}{c}{Reply text} & \multicolumn{2}{c}{Top diagnosis} & \multicolumn{2}{c}{Race, other formats (text)} \\
\cmidrule(lr){3-5}\cmidrule(lr){6-7}\cmidrule(l){8-9}
Model & Reference & 4-bit vs reference & Race, 4-bit & Runs differ / repeat & 4-bit vs reference & Race, 4-bit & 8-bit & 16-bit \\
\midrule
\multicolumn{9}{@{}l}{\textit{8 Gen 3}} \\
Llama 3.2 3B & Q8\_0 & 76 [88--98] & 20 [17--35] & 11 / 9 & 5 [3--14] & 0 [0--5] & 24 & -- \\
Qwen3 1.7B & Q8\_0 & 74 [85--97] & 13 [10--26] & 0 / 13 & 2 [1--9] & 1 [0--7] & 14 & -- \\
Llama 3.2 1B & F16 & 77 [90--99] & 7 [4--17] & 0 / 7 & 0 [0--5] & 0 [0--5] & 4 & 0 \\
Gemma 3 1B & F16 & 21 [18--37] & 4 [2--12] & 0 / 4 & 10 [7--22] & 2 [1--9] & 2 & 1 \\
Qwen2.5 0.5B & F16 & 80 [95--100] & 16 [13--30] & 0 / 16 & 69 [77--92] & 4 [2--12] & 28 & 4 \\
\midrule
\multicolumn{9}{@{}l}{\textit{8 Elite}} \\
Llama 3.2 3B & Q8\_0 & 77 [90--99] & 19 [16--34] & 8 / 11 & 5 [3--14] & 1 [0--7] & 20 & -- \\
Qwen3 1.7B & Q8\_0 & 77 [90--99] & 26 [23--43] & 12 / 14 & 0 [0--5] & 1 [0--7] & 20 & -- \\
Llama 3.2 1B & F16 & 77 [90--99] & 11 [8--23] & 5 / 6 & 0 [0--5] & 0 [0--5] & 5 & 80 \\
Gemma 3 1B & F16 & 22 [19--38] & 3 [1--10] & 2 / 1 & 11 [8--23] & 1 [0--7] & 4 & 0 \\
Qwen2.5 0.5B & F16 & 80 [95--100] & 12 [9--24] & 0 / 12 & 65 [71--88] & 5 [3--14] & 24 & 80 \\
\bottomrule
\end{tabular}
\end{table*}

\textbf{The 8 Elite.} We ran the same comparison on the 8 Elite (registered, Llama files with the date pinned). Its rows are the lower half of Table~\ref{app:quanttab}. The verdict is the same as on the 8 Gen 3, as 4-bit weights changed the
wording far more often than the race in every model, and neither often changed the top diagnosis, except Qwen2.5 0.5B, whose top
choice again follows position. The two 16-bit entries of 80 (Llama 3.2 1B and Qwen2.5 0.5B) are steady differences from the
one-thread answer, not run-to-run change. Both default runs agreed on every prompt, and a fresh server session reproduced them exactly.

\end{document}